%% file: arxiv_v1.tex
\documentclass[12pt]{article}
\input{macros}
\providecommand{\bZ}{\bm{Z}}
\providecommand{\bpi}{\bm{\pi}}
\providecommand{\bgam}{\bm{\gamma}}
\providecommand{\bGam}{\bm{\Gamma}}

\begin{document}
\if1\anon
  \title{\bf Selection-Free Inference for Mode-Based Estimators under the Plurality Rule}
  \author{
    Anik Burman,
    Abhirup Datta,
    Elizabeth L. Ogburn$^{\ast}$\\
    Department of Biostatistics, Johns Hopkins University
  }
  \date{}
  \maketitle
  \renewcommand{\thefootnote}{\fnsymbol{footnote}}
  \footnotetext[1]{Address for correspondence:
    \href{mailto:eogburn@jhu.edu}{eogburn@jhu.edu}
    }
  \renewcommand{\thefootnote}{\arabic{footnote}}
\fi
\if0\anon
  \bigskip\bigskip\bigskip
  \begin{center}
    {\LARGE\bf Selection-free inference for mode-based estimators
     under the Plurality Rule}
  \end{center}
  \medskip
\fi

\vspace{-3.2em}

\begin{abstract}
\setstretch{1}
\setlength{\parindent}{1.5em}
When several candidate instrumental variables are available but only some are valid, each provides an estimate of the same causal effect under a linear structural model, and the mode of the candidates is consistent under a \emph{plurality rule} assumption. To our knowledge, the sampling distribution of this mode estimator has not been derived, so confidence intervals have been obtained by selecting a set of valid instruments and treating it as known, or by bootstrapping. Assuming that the candidates are jointly asymptotically normal, which is standard in the instrumental variable and Mendelian randomization literatures, we prove a central limit theorem for a smoothed mode of the candidates under the plurality rule. We show that the smoothed mode is, to first order, a weighted average of the valid candidates, and hence root-$n$ consistent and asymptotically normal, although the valid set is never explicitly identified. The derivatives of the mode with respect to the candidates converge to the oracle weights without selection, and a plug-in variance estimator built from them yields a closed-form Wald interval, circumventing any candidate selection, sample splitting, or resampling. The limit does not depend on the choice of the kernel or of an admissible bandwidth. We verify that the conditions hold for the one-sample linear instrumental variable model and for two-sample summary-data Mendelian randomization. In simulations, our interval covers better at small sample sizes than the intervals based on two-stage hard thresholding and on the confidence interval method, and it reaches near-nominal coverage at smaller sample sizes than either.

\end{abstract}


\bigskip
\newpage

\section{Introduction}\label{s:intro}
Researchers often have access to many potential instrumental variables (IVs), some valid and some not, and which are valid is not known in advance. An instrument is valid if it is associated with the exposure, has no direct effect on the outcome, and is uncorrelated with the unmeasured factors that affect the outcome. The first condition can be checked from the data, but the other two cannot be verified.  Each candidate instrument gives an estimate of the causal effect that is consistent only if that instrument is valid, and the data on that instrument alone cannot tell us whether it is. The problem arises in particular in Mendelian randomization (MR), where the genetic variants associated with a phenotype are used as instruments for its effect on an outcome. Each variant yields an estimate of that effect, valid only if the variant has no pleiotropic effect, that is, no effect on the outcome through a pathway other than the phenotype \citep{bowden2016,hartwig2017}. The same pattern arises in spatial and temporal confounding, where estimates formed along different basis directions \citep{burman2025} or frequency bands \citep{schur2026} are valid only where the unmeasured confounder does not have support. What rescues all of these is a \emph{voting assumption}: the valid estimators make up either a majority of the candidates \citep{han2008,kang2016,bowden2016} or, more weakly, a plurality \citep{hartwig2017,guo2018}.

The plurality rule is strictly weaker than the majority rule. It requires only that no group of invalid estimators converging to the same biased value is as large as the group of valid estimators. The majority rule is nonetheless often preferred, because under a majority the problem can be handled using tools from robust statistics. The median of the candidates is then consistent \citep{han2008,bowden2016} for the causal parameter. \cite{kang2016} estimate the effect with a lasso penalty on the parameters that measure invalidity, and \cite{windmeijer2019} use the median as the initial estimate for an adaptive lasso that selects the invalid instruments consistently. The problem can also be treated as regression with contaminated observations \citep{schur2026}. 

Under the plurality rule, consistent point estimators include the mode-based estimator \citep{hartwig2017} and several alternatives \citep{guo2018,windmeijer2021,burgess2018,hartford2021,xue2021,lin2024}. A detailed review of these methods can be found in \citet{kang2025}.  Existing interval estimates under the plurality rule take one of three forms. The first method selects the candidates that appear valid and reports the usual interval for the estimator based on the selected set, as though it were known \citep{guo2018,windmeijer2021,lin2024,xue2021}. Its coverage is asymptotically valid pointwise, for each fixed data-generating distribution, because selection is correct with probability tending to one. It is not valid uniformly over distributions in which an invalid candidate lies close to the truth, and for these scenarios the coverage can fall well below the nominal level \citep{guo2023}. The second method does not rely on a single selected set. It takes the union of intervals over all plausible valid sets \citep{kang2022}, or searches over values of the effect and resamples the reduced form estimates \citep{guo2023}. These intervals remain valid when an invalid candidate lies close to the truth, at the price of greater width and computation. The third method avoids committing to a single valid set, through resampling or model averaging \citep{hartwig2017,burgess2018,burgess2020, xue2021}. We are not aware of a general proof of asymptotic coverage for the intervals of the third kind.

To our knowledge, there is no closed-form, selection-free interval with proven asymptotic coverage for the mode-based estimator, despite its wide use. In general, inference for a mode is difficult. Even for independent draws from a smooth density, kernel estimators of the mode converge more slowly than root-$n$ \citep{parzen1962,eddy1980,romano1988}, and the estimator of \citet{chernoff1964} has a non-Gaussian cube-root limit \citep{kimpollard1990}. We prove a central limit theorem (CLT) for a smoothed mode of the candidate estimators under the plurality rule, and from it we derive closed-form confidence intervals that need no selection step or resampling. Apart from the plurality rule, the main requirement is that the candidates are jointly asymptotically normal, which holds naturally when each of them is asymptotically linear. This is a standard property of IV and MR estimators, and we verify it for the linear IV model and for two-sample summary-data MR in a later section. The other ingredient of the CLT is smoothing. We create a kernel density estimate (KDE) from the candidate estimates and then take its mode as the estimator. We show that when the kernel bandwidth is larger than the sampling spread of the valid candidates but smaller than the distance to the nearest invalid one, the mode is, to first order, a weighted average of the valid candidates. Since an average of jointly normal quantities is normal, the CLT follows. Like the selection-based intervals, our guarantee is pointwise rather than uniform. 

Equivalently, we can say that the mode is to first order a weighted average of all the candidates, in which each valid candidate has a positive weight, and each invalid candidate has weight zero. We call these weights the \textit{oracle weights}, and they are unknown since the information about the identity of valid candidates is not known to us. However, we prove that the derivative of the mode with respect to each candidate can be computed in closed form from the data and converges to that candidate's oracle weight. The derivatives therefore identify the asymptotic distribution of the mode, and give a consistent variance estimator, without the valid set ever being identified. In most settings, the oracle weights are (proportional to) 1 for the valid candidates and 0 for invalid candidates, but our results extend to settings like MR methods that weight each genetic variant by its precision \citep{bowden2016,hartwig2017}. The oracle weight of a valid candidate is then proportional to the weight it is given while computing the mode. Because our method involves no hard thresholding or selection, a borderline candidate is never silently kept or dropped, and its derivative shows how much it contributes to the mode estimate. 

This has two main advantages over existing methods for uncertainty quantification. First, our method uses the full sample and avoids sample splitting or data carving, in which the selection of valid instruments, and sometimes estimation using those selected instruments, uses only part of the data and is therefore expected to be less precise in finite samples. Second, our method incorporates uncertainty in the selection of valid instruments into the estimation procedure via weights. Although asymptotically valid, procedures that first perform a selection step and then perform inference as if the valid instruments are known tend to underestimate the uncertainty in smaller samples. This is because whether an invalid instrument is selected in the first step changes from sample to sample, which adds to the true sampling variability but is not reflected in the variance estimate. Our method, on the other hand, downweights but does not exclude invalid instruments in finite sample estimation, and therefore the variability that they contribute is propagated through to our variance estimation. 

The paper is organized as follows. Section~\ref{s:method} sets up the problem and states the linearization result on which everything rests. Section~\ref{s:theory} gives the central limit theorem, the variance estimator and the confidence interval. Section~\ref{s:settings} verifies the assumptions for the IV and MR models, Section~\ref{s:sims} is a numerical illustration, and Section~\ref{s:disc} concludes. The supplement contains the proofs, the second-order
expansion of the mode, the coverage under nearly valid candidates and further numerical results.

\section{Background and setup}\label{s:method}\label{ss:motivate}

To motivate the problem, we begin with the multiple IV linear model of \cite{kang2016}. For each unit $i$ we observe an outcome $Y_i$, an exposure $D_i$ and $K$ candidate instruments $\bZ_i\coloneqq(Z_{i1},\dots,Z_{iK})^\top$. For $\bpi \coloneqq (\pi_1,\cdots,\pi_K)^\top$ and $\bgam \coloneqq (\gamma_1,\cdots,\gamma_K)^\top$, we assume the linear structural equation model $Y_i=D_i\theta_0+\bZ_i^\top\bpi+\epsilon_i$ and $D_i=\bZ_i^\top\bgam+\delta_i$, where $(\epsilon_i,\delta_i)$ is mean zero and uncorrelated with $\bZ_i$. The errors $\epsilon_i$ and $\delta_i$ may be correlated with each other, so the relationship between $D$ and $Y$ may be confounded. The parameter of interest is $\theta_0$, which is the true effect of $D$ on $Y$. \citet{kang2016} also include covariates, but we omit them for simplicity. Candidate instrument $k$ is valid if $\pi_k=0$ and $\gamma_k \neq 0$. The parameter $\pi_k$ encodes both of the untestable requirements for validity. In the potential outcomes formulation of \citet{kang2016}, it is the sum of two terms: the direct effect of $Z_k$ on the outcome, and the association of $Z_k$ with the unmeasured factors that affect the outcome. It is therefore zero when both requirements hold, and it is left unrestricted otherwise \citep{kang2016,guo2018}.  For each candidate instrument $k$, let $\hat\Gamma_k$ and $\hat\gamma_k$ be the $k$th coefficients in the least squares regressions of $Y$ and of $D$ on $\bZ$, respectively, and let $\hat\theta_k=\hat\Gamma_k/\hat\gamma_k$. This is the two-stage least squares (2SLS) estimator that uses $Z_k$ as the only instrument and the other candidates as additional covariates. Substituting the exposure model into the outcome one, we see that the reduced form for $Y$ has coefficients $\bm\Gamma=\theta_0\bgam+\bpi$ on $\bZ$. Hence, provided $\gamma_k\neq 0$, $\hat\theta_k$ converges to $\theta_0+\pi_k/\gamma_k$. There are $K$ candidate estimates of $\theta_0$, one per instrument. The valid ones are consistent for $\theta_0$, and the invalid ones are biased by $\pi_k/\gamma_k$. Under standard moment conditions, the least squares coefficients $(\hat{\bm\Gamma}^\top,\hat\bgam^\top)^\top$ are jointly asymptotically normal \citep{guo2018,windmeijer2021}. By the delta method, the $K$ ratios $\{\hat{\theta}_k, 1\le k \le K\}$ are also jointly asymptotically normal with a covariance that is, in general, not diagonal. The same holds in two-sample summary-data MR. The candidates are the Wald ratios $\hat\Gamma_j/\hat\gamma_j$ of coefficients from two genome-wide association studies, one for the outcome and one for the exposure. With variants in linkage equilibrium and non-overlapping studies, the $2K$ coefficients are independent and asymptotically normal \citep{zhao2020}. Therefore the ratios are independent and, by the delta method, jointly asymptotically normal with a diagonal covariance. Thus joint asymptotic normality of the candidate estimators is already standard in settings where plurality rule-based estimation is used. 

In full generality, our results apply to the following class of problems. We want to estimate the true causal effect $\theta_0\in\R$ of an exposure $D$ on an outcome $Y$, and we have $K$ \emph{candidate instruments} $Z_1,\dots,Z_K$. We assume throughout that $K$ is fixed. Each $Z_k$ gives a candidate estimator $\hat\theta_k$, and $n$ denotes the sample size. In the IV model above $n$ is the number of observations, and in two-sample MR the sizes of the two studies may differ but both grow proportionally to $n$. Candidate $k$ converges to $\theta_0+b_k$ as $n \to \infty$, with $b_k=0$ if the candidate is valid and $b_k\ne0$ if not.  So the set of valid candidates is $\V\coloneqq\{1\le k\le K:b_k=0\}$, which is unknown. We state the first condition on the candidates:

\begin{condition}[Joint asymptotic normality]\label{c:clt}
Defining $\xi_{k,n}\coloneqq n^{1/2}(\hat\theta_k-\theta_0-b_k)$ and
$\bm\xi_n\coloneqq(\xi_{1,n},\dots,\xi_{K,n})^\top$, we have $\bm\xi_n\dto N(0,\bSig)$ for
some covariance matrix $\bSig$.
\end{condition}

Having a well-defined set of candidates, we turn to the assumption that identifies $\theta_0$ using the candidates. Since $\V$ is unknown, any single candidate could be the valid one, so some restriction on the collection is needed to identify the causal effect. What makes the collection
usable is that the valid candidates share one limit, $\theta_0$, while the biases $b_k$ of the invalid ones in general differ from one another. Then $\theta_0$ is the most common limit under the plurality rule. In common examples, the rule counts every candidate once. More generally, a vote can give the candidates different weights. Because the weights can change which group receives the largest vote, we state the plurality rule with general weights. Let $a^*_k>0$ be the weight assigned to candidate $k$, which we call its \emph{voting weight}. Taking $a^*_k=1$ for every $k$ gives the unweighted case. An example of unequal weights is inverse-variance weighting, where $a^*_k$ is proportional to the inverse of the asymptotic variance of $\hat\theta_k$. Writing $\delta_b$ for a point mass at $b$, the \emph{limiting voting measure} defined as $\mm\coloneqq\sum_{k=1}^Ka^*_k\delta_{b_k}$ places mass $a^*_k$ at the limiting bias $b_k$ of candidate $k$, and the valid candidates form a single atom at zero, of mass $A_\V\coloneqq\sum_{k\in\V}a^*_k$. We now state the general plurality rule:

\begin{condition}[Weighted plurality]\label{c:margin}
Every atom of the measure $\mm$ located away from zero has mass strictly less than $A_\V$.
\end{condition}

In particular, $A_\V > 0$, so at least one candidate is valid. With uniform voting weights, Condition~\ref{c:margin} is the plurality rule of \citet{guo2018}. With unequal weights, what must be largest is the mass $\sum_{k\in\V}a^*_k$ and not the count $|\V|$, so a plurality by count is neither necessary nor sufficient, and the choice of $a^*_k$ is part of the identifying assumption rather than only a matter of efficiency \citep{hartwig2017}. Because $K$ is fixed and we work with pointwise asymptotics, in which each $b_k$ is fixed under a prespecified data-generating process and does not change with $n$, the invalid limits are bounded away from zero. We define:
\begin{equation}\label{eq:gap}
\Delta\coloneqq\min_{k\notin\V}|b_k|\ \in(0,\infty]
\end{equation}
to be the distance of the truth from the nearest invalid limit. With $\Delta=\infty$, every candidate is valid. The gap $\Delta$ is a consequence of the setup and not a further assumption, so we do not state it as a separate condition. The results of \cite{guo2018} for a fixed number of instruments (fixed $K$) are of the same kind. They take the invalid biases as fixed as $n$ grows and assume only the plurality rule, with no requirement on how fast the invalid candidates separate from the truth. The candidate estimates are typically continuously distributed, so no two of them coincide, and the mode of the $K$ points themselves is not defined. We therefore take the route of a smoothed mode and place a kernel $\K$ of bandwidth $h_n$ at each candidate. Since candidate $k$ carries voting weight $a^*_k$ in the plurality rule of Condition~\ref{c:margin}, the kernel placed at $\hat\theta_k$ is given the same weight, or a consistent estimate $\hat{a}_k^*$ of it. The height of each peak then reflects the mass of the corresponding atom of $\mm$, so that under Condition~\ref{c:margin} the highest peak is the one formed by the valid candidates. We define our mode as the maximizer of the resulting weighted KDE:
\begin{equation}\label{eq:est}
\hat\theta\coloneqq\argmax_{x\in\R}L_n(x),\qquad L_n(x)\coloneqq\sum_{k=1}^K\hat{a}_k^*\,\K\Big(\frac{x-\hat\theta_k}{h_n}\Big).
\end{equation}
If $a^*_k$ is known, as with equal weights $a^*_k=1$, we take $\hat{a}_k^* = a^*_k$. Otherwise $\hat{a}_k^*$ is estimated from the data with $\hat{a}_k^*\pto a^*_k$, as with inverse-variance weights $\hat{a}_k^*= 1/\widehat\bSig_{kk}$, where $\widehat\bSig_{kk}$ is a consistent estimate of the asymptotic variance of $\hat{\theta}_k$. With $\hat{a}_k^* = 1$, $L_n$ is the traditional KDE of the candidates up to the normalizing constant $1/(Kh_n)$, which does not affect the maximizer, and $\hat\theta$ is its mode irrespective of that.

The choice of the bandwidth is crucial here. All $K$ candidates enter the computation of $\hat\theta$ without being filtered, so it is the bandwidth $h_n$ that separates the valid candidates from the invalid ones. By Condition~\ref{c:clt} the valid candidates lie within $O_p(n^{-1/2})$ of $\theta_0$, while by Equation~\eqref{eq:gap} the invalid ones converge to limits at a distance of at least $\Delta$. The bandwidth must therefore be large relative to $n^{-1/2}$, so that the valid candidates agree on the mode, and small relative to $\Delta$, so that the invalid ones are kept out of it. Since $\Delta$ does not change with $n$, one could think of using a constant bandwidth below $\Delta$. We let the bandwidth tend to zero instead, for two reasons. First, $\Delta$ is unknown, so such a constant cannot be chosen in practice, whereas a bandwidth that tends to zero falls below every fixed $\Delta$ once $n$ is suitably large. The bandwidth can therefore be chosen without knowing how far the invalid candidates are from the truth. Second, for a kernel with unbounded support, such as the Gaussian, a constant bandwidth is not enough even if $h_n$ is below $\Delta$. The invalid candidates then shift the maximizer of $L_n$ by an amount that does not decrease with $n$, and $\hat\theta$ is in general not consistent for $\theta_0$. We therefore take a bandwidth that tends to zero, but more slowly than $n^{-1/2}$. The following conditions on the kernel $\K$ and the bandwidth $h_n$ make this argument precise.

\begin{condition}[Kernel]\label{c:kern}
$\K:\R\to\R$ is symmetric, bounded, strictly decreasing in $|t|$, twice continuously differentiable with $\K''(0)<0$, and has superpolynomial derivative tails, i.e. for $\bar\K(T)=\sup_{|t|\ge T}\{|\K(t)|+|\K'(t)|+|\K''(t)|\}$, $T^q\bar\K(T)\to0$ as $T\to\infty$ for every $q>0$.
\end{condition}

\begin{condition}[Bandwidth]\label{c:band}
$h_n=c_hn^{-\eta}\{1+o(1)\}$ for constants $c_h>0$ and $\eta\in(0,1/2)$, in particular $h_n\to0$ and $b_n\coloneqq n^{1/2}h_n\to\infty$.
\end{condition}

Condition~\ref{c:kern} holds for the Gaussian kernel and for the hyperbolic secant kernels $\K(t)=\mathrm{sech}(t)$ and $\K(t)=\mathrm{sech}^2(t)$. Strict monotonicity in $|t|$ ensures that the kernel has a unique maximum at zero, so that $\K''(0)\le0$, and the tail requirement controls the contribution of the candidates that are away from the mode. The requirement $\K''(0)<0$ therefore only asks that $\K''(0)$ be nonzero, which excludes flat-topped kernels such as $e^{-t^4/4}$. Its role is explained after Proposition~\ref{p:lin}. Condition~\ref{c:band} places the bandwidth between the two scales described above. Since $b_n = n^{1/2}h_n\to\infty$, the bandwidth is large relative to the sampling error of the valid candidates, and since $h_n\to0$, it is eventually small relative to the minimum separation $\Delta$ irrespective of its value. Thus we can think of the valid candidates as a spike at $\theta_0$ and the invalid ones as smaller spikes at least $\Delta$ away. A kernel centered on a spike has its maximum exactly at the spike, whatever the bandwidth, so a wider bandwidth introduces no smoothing bias. The only systematic error is what leaks in from the invalid spikes through the tails of the kernel. The tail assumption of Condition~\ref{c:kern} makes this error smaller than any power of $n$, because the bandwidth in Condition~\ref{c:band} decays as a power of $n$. This is the only place where the polynomial rate of the bandwidth is used. A data-driven bandwidth $\hat h_n$, as in Section~\ref{s:settings}, is also covered, provided $\hat h_n\asymp h_n$ in probability for some $h_n$ satisfying Condition~\ref{c:band}.

With a fixed gap, every invalid candidate is eventually far from the truth relative to its sampling error. In a given sample this need not be the case. An invalid candidate may have a small bias, not much larger than its standard error, and results that hold for a fixed $\Delta$ do not describe how the estimator behaves then. Such candidates are commonly represented by letting the biases tend to zero as $n$ grows. It is therefore of interest to know how fast the gap may shrink before the results fail. The proofs use $\Delta$ in only two ways: an invalid candidate must lie many bandwidths from the truth, $h_n\ll\Delta$, and the kernel must be negligible at that distance, through the factor $\bar\K\{\Delta/(2h_n)\}$. Both requirements still hold if the biases depend on $n$, so that $b_k=b_{k,n}$ and $\Delta=\Delta_n\to0$, provided the bandwidth tends to zero faster than $\Delta_n$ while staying above $n^{-1/2}$. For instance, if $\Delta_n\ge c\,n^{-\kappa}$ with $\kappa<\eta<1/2$, then $\Delta_n/h_n$ still grows polynomially and the contribution of the invalid candidates remains smaller than any power of $n$. For the Gaussian kernel it is enough that $\Delta_n/h_n\ge C(\log n)^{1/2}$ for a large enough constant $C$. Under Condition~\ref{c:band} this allows $\Delta_n$ of order $n^{-\eta}(\log n)^{1/2}$, which approaches $n^{-1/2}$ as $\eta$ approaches $1/2$ but stays above the separation of order $(\log n/n)^{1/2}$ that \citet{guo2023} uses to describe the invalid instruments that are hard to detect at a given $n$. What changes in practice is that the bandwidth must then be chosen below an unknown $\Delta_n$, so the choice of $h_n$ carries an assumption on the rate at which the invalid limits approach the truth. We do not prove this extension here.

The following proposition shows that $\hat\theta$, although it is defined as a maximizer of $L_n$ in Equation~\eqref{eq:est}, is to first order the weighted average of the valid candidates, with weights proportional to the voting weights $a^*_k$, even though the valid set is never explicitly identified. We define $w^*_k\coloneqq a^*_k/A_\V$ for $k\in\V$ and $w^*_k\coloneqq0$ otherwise. These are the \emph{oracle weights}, because they are what one would use if $\V$ were known.

\begin{proposition}[Linearization]\label{p:lin}
Assume Conditions~\ref{c:clt}--\ref{c:band}, with $K$ fixed. Then, with probability tending to one, the maximizer in \eqref{eq:est} is unique, and
$$
\hat\theta=\sum_{k\in\V}w^*_k\hat\theta_k+o_p(n^{-1/2}).
$$
\end{proposition}

\begin{corollary}\label{c:average}
With uniform voting weights $a^*_k = 1$ and $p=|\V|$, $\hat\theta=p^{-1}\sum_{k\in\V}\hat\theta_k+o_p(n^{-1/2})$.
\end{corollary}

Proposition~\ref{p:lin} together with Condition~\ref{c:clt} is the reason why the mode is root-$n$ consistent and asymptotically normal here while the classical kernel mode is not (Remark~\ref{r:rates}), and it is what the rest of the paper builds on. The idea behind the proof is as follows. The maximizer $\hat{\theta}$ solves the first-order condition $L_n'(\hat{\theta}) = h_n^{-1}\sum_{k=1}^K\hat{a}_k^*\K'\{(\hat\theta-\hat\theta_k)/h_n\}=0$, and under Condition~\ref{c:margin} it lies near $\theta_0$. By Equation~\eqref{eq:gap} the invalid candidates are then at least $\Delta/(2h_n)$ bandwidths away, so by the tail assumption in Condition~\ref{c:kern}, their terms in $L'_n(\hat{\theta})$ are smaller than any power of $n$. For the valid candidates the argument of $\K'$ tends to zero, because both $\hat\theta$ and $\hat\theta_k$ are within $o_p(h_n)$ of $\theta_0$. Near zero, a first-order Taylor expansion gives $\K'(u)=\K''(0)\,u+o(u)$, because $\K'(0)=0$. Since $\K''(0)\ne0$, the first-order condition therefore reduces to $\sum_{k\in\V}\hat{a}_k^*(\hat\theta-\hat\theta_k)\approx0$, which gives $\hat\theta\approx\sum_{k\in\V}\hat{a}_k^*\hat\theta_k/\sum_{k\in\V}\hat{a}_k^*$. A detailed proof of the proposition is provided in Section~\ref{app:fixed} of the supplement.

\section{Inference for the mode}\label{s:theory}\label{s:noselect}
\subsection{Asymptotic distribution of the mode}

We start by denoting by $\bm w^*\coloneqq(w^*_1,\dots,w^*_K)^\top$ the vector of oracle weights defined in the last section.  As in Section~\ref{s:method}, $\hat{a}_k^*$ is either the known voting weight $a^*_k$ or a consistent estimate of it, and we assume this throughout without mentioning it explicitly. Then we have the following result on the asymptotic behavior of our smoothed mode.  

\begin{theorem}[Root-$n$ limit]\label{t:main}
Assume Conditions~\ref{c:clt}--\ref{c:band}, with $K$ fixed. Then
$$
n^{1/2}(\hat\theta-\theta_0)\ \dto\ N(0,\tau^2),
$$
where $\tau^2\coloneqq\bm w^{*\top}\bSig\bm w^* = A_\V^{-2}\sum_{k,l\in\V}a^*_ka^*_l\bSig_{kl}$ for the limiting covariance matrix $\bSig = ((\bSig_{kl}))$ in Condition~\ref{c:clt}.
\end{theorem}
\begin{corollary}\label{cor:uniform}
With uniform voting weights $a^*_k=1$ and $p=|\V|$, the asymptotic variance in Theorem~\ref{t:main} is $\tau^2=p^{-2}\bm1_\V^\top\bSig\bm1_\V$, where $\bm1_\V$ is the indicator vector of the set $\V$.
\end{corollary}

Theorem~\ref{t:main} follows from Proposition~\ref{p:lin} and Condition~\ref{c:clt} by the continuous mapping theorem and Slutsky's theorem (Section~\ref{app:fixed} of the supplement). The asymptotic variance $\tau^2$ depends only on the valid candidates. Nothing in the theorem depends on the specific choice of kernel or bandwidth, as long as Conditions~\ref{c:kern} and~\ref{c:band} are satisfied. Any two such choices give the same $\bm w^*$ and $\tau^2$, and the corresponding estimators differ by $o_p(n^{-1/2})$ (see Section~\ref{app:masterstmt} of the supplement for more details).

\begin{remark}[Why root-$n$]\label{r:rates}
The classical kernel mode, computed from $n$ observations drawn from a fixed density, converges at rate $n^{-2/7}$ in general \citep{eddy1980,romano1988}. This is because the mode is typically identified as the flat peak of a density, resulting in a derivative-estimation problem with a bias--variance trade-off. Here, however, the valid candidates collapse onto a point at rate $n^{-1/2}$, so the mode is located by a cluster that sharpens as fast as the candidates themselves converge, and it inherits their rate. Section~\ref{s:rates} of the supplement makes a precise comparison between the mode of a fixed density and the mode of a set of candidates that concentrates as $n$ grows.
\end{remark}

\subsection{Variance estimation and the Wald interval}\label{ss:deriv}

Theorem~\ref{t:main} is usable only if $\tau^2$ can be estimated, and $\tau^2$ is built from the oracle weights, which are defined through the unknown $\V$. What makes them estimable is the fact that $\hat\theta$, unlike the selected-set estimator of \cite{guo2018}, is a smooth
function of the candidate vector, and it solves $L_n'(\hat\theta)=0$. We can therefore use the implicit function theorem to compute the partial derivative of $\hat{\theta}$ with respect to each candidate $\hat{\theta}_k$. Let us denote $u_k\coloneqq(\hat\theta-\hat\theta_k)/h_n$. Differentiating $L_n'(\hat{\theta}) = h_n^{-1}\sum_{k=1}^K\hat{a}_k^*\K'(u_k)=0$ with respect to $\hat\theta_k$, with the voting weights and the bandwidth held fixed, gives
\begin{equation}\label{eq:w}
\hat w_k\coloneqq\frac{\partial\hat\theta}{\partial\hat\theta_k} =\frac{\hat{a}^*_k\,\K''(u_k)}{\sum_{l=1}^K \hat{a}^*_l\,\K''(u_l)},\qquad k=1,\dots,K.
\end{equation}
We call $\{\hat w_k: 1 \leq k \leq K\}$ the \emph{derivative weights}. They are not the voting weights $\{\hat{a}^*_k\}$, which are chosen by the user and determine how much each candidate's vote counts. The derivative weights $\{\hat w_k\}$ are computed from the data and capture how much each candidate moves the mode.

\begin{proposition}[Derivative weights]\label{p:weights}
Assume Conditions~\ref{c:clt}--\ref{c:band}. Then, with probability tending to one, the derivative weights in \eqref{eq:w} are well defined, and $\hat w_k\pto w^*_k = \dfrac{a^*_k}{A_\V} \mathbf{1}_{\{k \in \V\}}$ for every $1 \le k\le K$.
\end{proposition}

The proof, in Section~\ref{app:fixed} of the supplement, also shows that $\hat\theta$ is continuously differentiable in the candidates with probability tending to one, which justifies the differentiation leading to \eqref{eq:w}. By \eqref{eq:w} the derivative weights sum to one, so to first order the mode is a weighted average of the candidates with these weights, and each $\hat w_k$ is the share of the curvature of $L_n$ at its peak that candidate $k$ contributes. Since $w^*_k$ is positive on $\V$ and zero elsewhere, Proposition~\ref{p:weights} says that in the limit these weights separate the valid candidates from the invalid ones without the user needing to explicitly select them. The mechanism that drives this separation is the curvature of the kernel. For a valid candidate $k$, $\hat\theta$ and $\hat\theta_k$ both lie within $O_p(n^{-1/2})$ of $\theta_0$ while $h_n\gg n^{-1/2}$, so $u_k\to0$ and $\K''(u_k)\to\K''(0) \neq 0$, the same value for every valid $k$. For an invalid candidate, $|u_k|\to\infty$ and $\K''(u_k)\to0$ at the rate of the kernel's tails, so that, by Condition~\ref{c:kern}, $\hat w_k=O_p[\bar\K\{\Delta/(2h_n)\}]=o_p(n^{-q})$ for every $q>0$ when $k\notin\V$. The common factor $\K''(0)$ cancels between the numerator and the denominator, and what is left for a valid candidate is approximately $\hat{a}_k^* / \sum_{l \in \V} \hat{a}_l^*$, which converges to $w^*_k$.

With the derivative weights in hand, we estimate $\tau^2=\bm w^{*\top}\bSig\bm w^*$ by the plug-in $\hat\tau^2\coloneqq\hat{\bm w}^\top\widehat\bSig\hat{\bm w}$, where $\hat{\bm w}\coloneqq(\hat w_1,\dots,\hat w_K)^\top$ and $\widehat\bSig$ is an estimator of $\bSig$ computed from the same sample. This estimator has the form of a delta-method variance. We then form the Wald interval $I_n\coloneqq\hat\theta\pm z_{1-\alpha/2}\,\hat\tau/n^{1/2}$, where $z_{1-\alpha/2}$ is the $1-\alpha/2$ quantile of the standard normal distribution. This is our second main result.
\begin{theorem}[Single-sample inference]\label{t:infer}
Assume Conditions~\ref{c:clt}--\ref{c:band}, with $K$ fixed, and that $\widehat\bSig\pto\bSig$. Then $\hat\tau^2\pto\tau^2$. If in addition $\tau^2>0$, then $\Pr(\theta_0\in I_n)\nto 1-\alpha$.
\end{theorem}
\label{ss:onesample}\label{ss:compare}\label{ss:boundary}\label{ss:guo}
One point to note here is that when the voting weights $a^*_k$ are themselves estimated by $\hat{a}_k^*$, their consistency is also needed for Theorem~\ref{t:infer}. The theorem shows that $I_n$ is an asymptotic $1-\alpha$ confidence interval for $\theta_0$. Its coverage tends to the nominal level as $n$ grows, and its coverage at finite $n$ is examined in the simulations of Section~\ref{s:sims}. Consistency of $\widehat\bSig$ along with Proposition~\ref{p:weights} ensures that $\hat\tau^2$ is consistent for $\tau^2$. The condition $\tau^2>0$ excludes a degenerate limit in Theorem~\ref{t:main} and is needed only for the coverage statement. It holds, in particular, whenever the covariance matrix $\bSig_{\V\V}$ of the valid candidates is positive definite. There is no selection step, so there is no need to hold observations back to decouple selection from inference. $\hat\theta$, $\hat{\bm w}$ and $\widehat\bSig$ are all computed from the same $n$ observations, and $\hat\tau^2$ is the plug-in variance built from the derivative of $\hat\theta$, available in closed form at $O(K)$ cost for the derivative weights and $O(K^2)$ for the quadratic form, with no resampling. Section~\ref{ss:sim-split} of the supplement compares reusing the sample with an honest split. Reusing the sample leaves the coverage unchanged, while the split increases the interval length by $42\%$.

Selection-based methods reach their own oracle limit once the selection has settled \citep{guo2018,windmeijer2021}. But a selected set is a discontinuous function of the data, and their intervals treat the selected set as known. At finite $n$, the distribution of a selected-set estimator is a mixture over the selection event, and the plug-in interval carries no guarantee until the selection is correct with high probability. When the selected set contains an invalid candidate, that candidate receives the same importance as a valid one in both the point estimate and the variance estimate, hampering the coverage. The smoothed mode does not have this discontinuity as no candidate is removed. The invalid candidates are instead down-weighted smoothly through the derivative weights, which govern both their influence on $\hat\theta$ and their contribution to $\hat\tau^2$. This is the reason for the better coverage of our interval in the simulations of Section~\ref{s:sims}, especially in small samples, where a selection method is more likely to retain an invalid candidate. Our proposed interval is valid pointwise, under separation. By Equation~\eqref{eq:gap}, the invalid limits lie at a fixed distance of at least $\Delta$ from the truth. A candidate whose invalidity is of order $n^{-1/2}$ is not covered by this setup. This limitation is not specific to our method. The oracle intervals of selection methods have it as well \citep{guo2023}. For the smoothed mode, such a candidate is pooled with the valid candidates at every admissible bandwidth, because Condition~\ref{c:band} requires $h_n\gg n^{-1/2}$ precisely so that the valid candidates are pooled. Proposition~\ref{p:boundary} in the supplement makes this argument exact. If one candidate $j$ has bias $b_{j,n}=c\,n^{-1/2}$ for a fixed constant $c\neq 0$, the limit distribution of $n^{1/2}(\hat\theta-\theta_0)$ acquires a mean shift $\tilde w_jc$ with $\tilde w_j=a^*_j/(A_\V+a^*_j)$, and the coverage of $I_n$ falls below $1-\alpha$, tending to zero as $|c|$ grows.

\section[Instrumental variables and Mendelian randomization]{Examples}\label{s:settings}

In this section, we demonstrate how our theory applies to settings that appear frequently in the methodological and applied literature. 

\subsection{Invalid instruments}\label{ss:plurality-iv}
We return to the linear IV model of Section~\ref{s:method}, $Y_i=D_i\theta_0+\bZ_i^\top\bpi+\epsilon_i$ and $D_i=\bZ_i^\top\bgam+\delta_i$, where $\theta_0$ is the causal effect of the exposure on the outcome, $\bgam$ contains the effects of the candidate instruments on the exposure, and $\bpi$ measures their invalidity, with $\pi_k=0$ for a valid candidate. Its reduced forms are $Y_i=\bZ_i^\top\bGam+\nu_i$ and $D_i=\bZ_i^\top\bgam+\delta_i$, with $\bGam=\theta_0\bgam+\bpi$ and $\nu_i=\theta_0\delta_i+\epsilon_i$. Let $\mathbf Z$ be the $n\times K$ matrix with rows $\bZ_i^\top$, and let $\mathbf Y\coloneqq(Y_1,\dots,Y_n)^\top$ and $\mathbf D\coloneqq(D_1,\dots,D_n)^\top$. With $\hat Q\coloneqq n^{-1}\mathbf Z^\top\mathbf Z=n^{-1}\sum_{i=1}^n\bZ_i\bZ_i^\top$, the least squares estimators of the reduced-form coefficients are $\hat\bGam=(\mathbf Z^\top\mathbf Z)^{-1}\mathbf Z^\top\mathbf Y=\hat Q^{-1}(n^{-1}\sum_{i=1}^n\bZ_iY_i)$ and $\hat\bgam=(\mathbf Z^\top\mathbf Z)^{-1}\mathbf Z^\top\mathbf D=\hat Q^{-1}(n^{-1}\sum_{i=1}^n\bZ_iD_i)$, and the candidate estimates are $\hat\theta_k=\hat\Gamma_k/\hat\gamma_k$, as in Section~\ref{s:method}. Substituting the reduced forms into these formulas expresses the estimation errors in terms of the reduced-form errors $\nu_i$ and $\delta_i$, as $\hat\bGam-\bGam=\hat Q^{-1}(n^{-1}\sum_i\bZ_i\nu_i)$ and $\hat\bgam-\bgam=\hat Q^{-1}(n^{-1}\sum_i\bZ_i\delta_i)$. Writing $\theta_k = \Gamma_k/\gamma_k=\theta_0+b_k$ with $b_k=\pi_k/\gamma_k$, and $e_k$ for the $k$th unit vector, we therefore have:
\begin{equation*}
    \begin{split}
        \hat\theta_k-\theta_k
= \frac{(\hat\Gamma_k-\Gamma_k)-\theta_k(\hat\gamma_k-\gamma_k)}{\hat\gamma_k} 
= \frac{e_k^\top\hat Q^{-1}}{\hat\gamma_k}\frac1n\sum_{i=1}^n\bZ_i(\epsilon_i-b_k\delta_i),
    \end{split}
\end{equation*}
since $\nu_i-\theta_k\delta_i=\epsilon_i-b_k\delta_i$. The right-hand side is an average of mean-zero terms multiplied by a factor that converges in probability, and replacing $\hat Q$ and $\hat\gamma_k$ by their limits $Q\coloneqq\E(\bZ_i\bZ_i^\top)$ and $\gamma_k$ changes it only by $o_p(n^{-1/2})$. Each candidate is therefore asymptotically linear, i.e., we can write:
\begin{equation}\label{eq:al}
n^{1/2}(\hat\theta_k-\theta_0-b_k) =n^{-1/2}\sum_{i=1}^n\psi_k(\bm W_i)+o_p(1),
\end{equation}
where $\bm W_i\coloneqq(\bZ_i^\top,D_i,Y_i)^\top$ denotes the data on unit $i$, and the function on the RHS $ \psi_k(\bm W_i)\coloneqq \gamma_k^{-1}e_k^\top Q^{-1}\bZ_i\,(\epsilon_i-b_k\delta_i)$ is the influence function of candidate $k$. It has mean zero because $\epsilon_i$ and $\delta_i$ are uncorrelated with $\bZ_i$, and it has a finite second moment when $\bZ_i$, $\epsilon_i$ and $\delta_i$ have finite fourth moments. The details are in Section~\ref{app:setup} of the supplement. Equation~\eqref{eq:al} for each of the $K$ candidates gives Condition~\ref{c:clt} with $\bSig_{kl}=\E\{\psi_k(\bm W)\psi_l(\bm W)\}$, where $\bm W$ is a generic copy of $\bm W_i$, by the multivariate central limit theorem (Lemma~\ref{l:jointclt} in the supplement).
\begin{proposition}[Instrumental variables]\label{p:iv}
In the model of Section~\ref{s:method}, suppose that $(\bZ_i,\epsilon_i,\delta_i)$ are independent and identically distributed with (a) $\E(\bZ_i\epsilon_i)=0$ and $\E(\bZ_i\delta_i)=0$, (b) $Q=\E(\bZ_i\bZ_i^\top)$ positive definite and $\gamma_k\ne0$ for every $k$, (c) finite fourth moments of $\bZ_i$, $\epsilon_i$ and $\delta_i$, and (d) $\E(\epsilon_i^2\mid\bZ_i)>0$ almost surely. Let $b_k=\pi_k/\gamma_k$, let $\psi_k$ be the influence function defined above, and define its plug-in version $\hat\psi_k(\bm W_i)=e_k^\top\hat Q^{-1}\bZ_i\,(\hat\nu_i-\hat\theta_k\hat\delta_i)/\hat\gamma_k$, where $\hat\nu_i\coloneqq Y_i-\bZ_i^\top\hat\bGam$ and $\hat\delta_i\coloneqq D_i-\bZ_i^\top\hat\bgam$ are the reduced-form residuals. Then:
\begin{enumerate}
\item[(i)] \eqref{eq:al} holds for every $k$ with this $b_k$ and $\psi_k$, so that Condition~\ref{c:clt} holds with $\bSig_{kl}=\E\{\psi_k(\bm W)\psi_l(\bm W)\}$.
\item[(ii)] $\bSig_{\V\V}$ is positive definite, so that $\tau^2>0$.
\item[(iii)] $\widehat\bSig\coloneqq n^{-1}\sum_{i=1}^n\hat{\bm\psi}(\bm W_i)\hat{\bm\psi}(\bm W_i)^\top\pto\bSig$, where $\hat{\bm\psi}\coloneqq(\hat\psi_1,\dots,\hat\psi_K)^\top$.
\end{enumerate}
\end{proposition}
The proof is in Section~\ref{app:setup} of the supplement. The assumptions are those of least squares on the reduced forms, plus a non-degenerate structural error. The same formula $\hat\psi_k$ is used for every candidate, valid or not, so $\widehat\bSig$ does not require knowing $\V$. The estimator in part (iii) is the usual heteroskedasticity-robust covariance estimator, applied to the estimated influence functions. Condition~\ref{c:margin} is the plurality rule applied to $b_k=\pi_k/\gamma_k$, so Theorems~\ref{t:main} and~\ref{t:infer} hold in the model of \citet{guo2018} with no further assumptions.

\subsection{Mendelian randomization}\label{ss:mr}
In two-sample summary-data Mendelian randomization \citep{bowden2016,hartwig2017} one observes, for variant $j$, an estimated exposure coefficient $\hat\gamma_j$ from one genome-wide association study and an outcome coefficient $\hat\Gamma_j$ from an independent one, together with their standard errors $\hat\sigma_{Xj}$ and $\hat\sigma_{Yj}$. The model is $\Gamma_j=\theta_0\gamma_j+\alpha_j$, with $\alpha_j$ the pleiotropic effect of variant $j$, and the candidate is the Wald ratio $\hat\theta_j=\hat\Gamma_j/\hat\gamma_j$, with limit $\theta_j=\theta_0+\alpha_j/\gamma_j$. Each coefficient is estimated by a regression of the trait on a single variant in a large sample, so it is asymptotically normal. The exposure coefficients are independent of the outcome coefficients because the two studies do not share subjects. Within a study, the coefficients of different variants are treated as independent when the variants are selected to be in linkage equilibrium. Their correlation is then not exactly zero, but it is negligible because a single variant explains a very small proportion of the variance of the trait \citep{zhao2020}. Assumption (a) of the following proposition states this standard model for summary data, and Condition~\ref{c:clt} then follows by the delta method.

\begin{proposition}[Two-sample summary-data Mendelian randomization]\label{p:mr}
Let the sizes of the two studies grow proportionally to $n$, and suppose that (a) $n^{1/2}(\hat\gamma_j-\gamma_j)\dto N(0,s^2_{Xj})$ and $n^{1/2}(\hat\Gamma_j-\Gamma_j)\dto N(0,s^2_{Yj})$ jointly over $j=1,\dots,K$, with all $2K$ limits independent, (b) $\gamma_j\ne0$ and $s_{Yj}>0$ for every $j$, and (c) $n^{1/2}\hat\sigma_{Xj}\pto s_{Xj}$ and $n^{1/2}\hat\sigma_{Yj}\pto s_{Yj}$. Then:
\begin{enumerate}
\item[(i)] Condition~\ref{c:clt} holds with $b_j=\alpha_j/\gamma_j$ and $\bSig$ diagonal, with $\bSig_{jj} = (s^2_{Yj}+\theta_j^2s^2_{Xj})/\gamma_j^2$.
\item[(ii)] $\bSig_{\V\V}$ is positive definite, so that $\tau^2 > 0$.
\item[(iii)] $\widehat\bSig_{jj}\coloneqq n(\hat\sigma^2_{Yj}+\hat\theta_j^2\hat\sigma^2_{Xj})/\hat\gamma_j^2\pto\bSig_{jj}$.
\end{enumerate}
\end{proposition}

Condition~\ref{c:margin} with uniform voting weights is exactly the zero modal pleiotropy assumption of \citet{hartwig2017}, and with inverse-variance weights it is the weighted form of that assumption, which they state for their weighted mode-based estimate. Under either form, Theorem~\ref{t:infer} returns in closed form, with a proved limit, an interval of the kind they obtain by bootstrap. Because $\bSig$ is diagonal here, the variance estimate reduces to $\hat\tau^2=\sum_{j=1}^K\hat w_j^2\widehat\bSig_{jj}$. With individual-level data on the same subjects, $\bSig$ is not diagonal. The candidates should then be formed from the multivariate reduced form as in Section~\ref{ss:plurality-iv}, and $\widehat\bSig$ should be the full matrix of Proposition~\ref{p:iv}, including its off-diagonal entries.

Our theory also says how to choose the bandwidth. Condition~\ref{c:band} asks it to be larger in order than the standard error of the candidates, and to tend to zero, so that it is eventually smaller than the gap $\Delta$. As explained in Section~\ref{s:method}, a constant bandwidth is not enough. A constant below $\Delta$ cannot be chosen when $\Delta$ is unknown, and for the Gaussian kernel even such a constant leaves a contribution from the invalid candidates that does not vanish with increasing sample size. The default of \citet{hartwig2017} is a Gaussian kernel with bandwidth a multiple $\varphi$ of a Silverman-type rule, computed from the smaller of the standard deviation and the scaled median absolute deviation of the $K$ candidates. It is not chosen in relation to the sample size, and it fails Condition~\ref{c:band} in one of two ways. If the valid candidates are not a majority, both measures of spread include the invalid candidates and the bandwidth tends to a positive constant, which need not be below $\Delta$, so the contribution of the invalid candidates does not vanish. If the valid candidates are a majority, the median absolute deviation is computed within the valid cluster and shrinks at the same rate $n^{-1/2}$ as the standard errors, so the bandwidth never becomes large relative to the spread of the valid candidates, which the linearization in Proposition~\ref{p:lin} requires. These two failures are consistent with the sensitivity to $\varphi$ reported by \citet{burgess2018}. A scale-free rule that satisfies Condition~\ref{c:band} is $h_n=c\,\mathrm{med}_k(\mathrm{SE}_k)\,n^{1/4}$, where $\mathrm{SE}_k$ is the standard error of candidate $k$ and $c>0$ is a constant, and that is what we use in our simulations, with $c=0.5$.

\section{Numerical illustration}\label{s:sims}
\subsection{Design}\label{ss:design}
We simulate data from the linear IV model of Section~\ref{s:method}, $Y_i=D_i\theta_0+\bZ_i^\top\bpi+\epsilon_i$ and $D_i=\bZ_i^\top\bgam+\delta_i$, with $K=20$ candidate instruments and $\theta_0=0.5$. The instruments $\bZ_i$ are independent draws from $N(0,I_{20})$, and the errors are $\epsilon_i=U_i+e_{Yi}$ and $\delta_i=U_i+e_{Di}$, where $U_i$, $e_{Yi}$ and $e_{Di}$ are independent $N(0,0.25)$ variables. The common term $U_i$ makes $\epsilon_i$ and $\delta_i$ correlated, so the exposure is confounded. Every instrument has the same strength, $\gamma_k=0.5$. The candidates are the reduced-form ratios, and $\widehat\bSig$ is the heteroskedasticity-robust covariance estimator of Proposition~\ref{p:iv}, all from the same $n$ observations. We set $\pi_k=b_k\gamma_k$, so candidate $k$ converges to $\theta_0+b_k$ and instrument $k$ is valid when $b_k=0$. Two designs, D1 and D2, share the same twenty instruments, six of them valid. Twelve of the invalid ones are far from the truth, with $b_k=-0.7,-0.7, 1.2,1.2,-1.0,1.5,-1.3,1.8,-1.6,2.1,-1.9,2.4$, so the largest invalid group has two members. The designs differ only in the two remaining invalid instruments, one on each side of the truth. In D1 they have $b_k=0.5$ and $-0.55$, so no invalid limit lies within $0.5$ of $\theta_0$ and $\Delta=0.5$. In D2 they have $b_k=0.3$ and $-0.35$, inside that band, and $\Delta=0.3$. In both designs the plurality rule holds, with six valid instruments against at most two invalid ones sharing a common limit, but the majority rule fails.  Each design is run at 11 sample sizes from $n=100$ to $n=5000$, with $1000$ replicates at each. The kernel is Gaussian, the voting weights are uniform and the bandwidth is the scale-free rule of Section~\ref{ss:mr}, $h_n=0.5\,\mathrm{med}_k(\mathrm{SE}_k)\,n^{1/4}$, with the same constant in both designs and at every $n$. The competitors are the two selection methods, two-stage hard thresholding (TSHT) of \citet{guo2018} and the confidence interval method (CIIV) of \citet{windmeijer2021}, and the mode-based estimate (MBE) of \citet{hartwig2017} with $\varphi=1$ and bootstrap standard errors. The oracle is two-stage least squares on the true valid set. We report the coverage of the nominal $95\%$ interval and the interval length relative to the oracle's. Details about the implementation of each method are in Section~\ref{app:simstudy} of the supplement.

\subsection{Results}\label{ss:sim-results}

\begin{figure}[ht]
\centering
\includegraphics[width=0.83\textwidth]{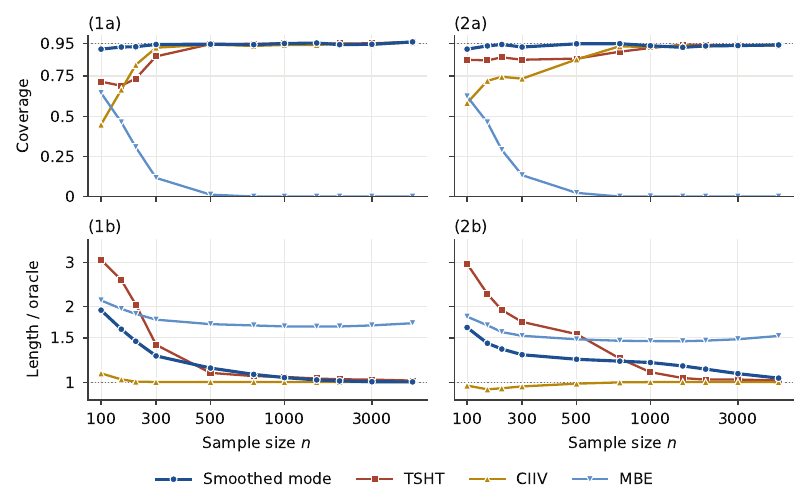}
\caption{Simulation results for design D1 (panels 1a and 1b) and design D2 (panels 2a and 2b). The top panels (a) show the coverage of the nominal 95\% interval, with the dotted line at 0.95. The bottom panels (b) show the interval length relative to the oracle's.}
\label{f:sim-main}
\end{figure}

Figure~\ref{f:sim-main} shows the results. In both designs, the smoothed mode covers $0.92$ at $n=100$ and at least $0.93$ from $n=150$. The competitors need more data, and how much more depends on where the nearest invalid instruments lie relative to the valid ones.
In D1 the gain is at small $n$. TSHT and CIIV keep an invalid instrument in $33\%$ and $85\%$ of replicates at $n=100$. Their plug-in intervals treat the selected set as known, and their coverage is $0.72$ and $0.45$. Both reach coverage close to the nominal level at $n=500$, once the selection has settled. The interval of the smoothed mode is wider than the oracle's but shorter than those of TSHT and the MBE at small $n$. At $n=100$ it is {$1.93$} times as long as the oracle's, against $3.06$ times for TSHT and $2.11$ times for the MBE. The CIIV interval is close to the oracle's in length at $n=100$, but it has the coverage of $0.45$ reported above. The interval length for the smoothed mode is within $5\%$ of the oracle's from $n=1000$, whereas the MBE interval remains about $1.7$ times as long as the oracle's from $n=500$.

Design D2 differs from D1 only in that the two nearest invalid instruments are closer to the truth, and the selection-based methods then need much more data. CIIV keeps an invalid instrument in $99\%$ of replicates at $n=100$, $60\%$ at $n=300$ and $21\%$ at $n=500$, with coverage ranging from $0.58$ to $0.85$ up to $n=500$. It reaches the nominal level at $n=750$. Coverage of TSHT ranges from $0.85$ to $0.87$ up to $n=500$ and reaches the near-nominal level only at $n=1500$, three times the sample size it needs in D1. From $n=500$ it keeps an invalid instrument in at most $2\%$ of replicates, so most of its misses occur when no invalid instrument is kept. The smoothed mode needs only $n=150$ in both designs to reach near-nominal coverage. It does not separate the near pair from the valid candidates at these sample sizes. It pools them, and because their derivative weights enter $\hat\tau$, the interval accounts for them. The price is length, $1.20$ times the oracle's at $n=1000$, falling to $1.04$ at $n=5000$ as the bandwidth becomes small relative to the gap.

The bandwidth of the MBE does not shrink with $n$, as Section~\ref{ss:mr} anticipates. The valid instruments are not a majority, so its default rule is computed from the spread of all twenty candidates, and the bandwidth tends to about $0.6$, which is larger than $\Delta$ in both designs. Its kernel therefore gives weight to several of the fourteen invalid candidates at every sample size, and its coverage falls from $0.65$ in D1 and $0.62$ in D2 at $n=100$ to about $0.02$ or less from $n=500$ in both designs. This is not surprising, because a bandwidth larger than $\Delta$ cannot keep the invalid candidates out of the mode. It shows an important limitation of the MBE when its bandwidth is not adapted to the sample size.

\section{Discussion}\label{s:disc}
The contribution of this paper is a distribution theory for a kind of estimator already in use, the mode of the candidate estimates in the multiple, possibly invalid, IV setting. Under a plurality rule the mode is known to be consistent. We show that a smoothed version of this mode is asymptotically equivalent to a weighted average of the valid candidates, and is therefore root-$n$ consistent and asymptotically normal, and its variance can be estimated in closed form from one sample. The key step replaces a selection indicator by a smooth weight that can be consistently estimated from the data. Under the conditions of Section~\ref{s:method}, this gives asymptotically valid inference without first selecting a valid set. In summary-data MR with inverse-variance voting weights, the limit coincides to first order with inverse-variance weighting on the valid set. The same device should apply whenever a robust estimator is defined as the maximizer of a smooth criterion over candidate estimates.

Three limitations should be stated. The first is shared by every method that relies on the plurality rule. The rule is an assumption about the data-generating process and cannot be tested. If it fails, the candidates may agree on a wrong answer, and the standard error will not be a reflection of that. Second, the interval is valid pointwise rather than uniformly, as are those of the selection-based methods \citep{guo2018,windmeijer2021,lin2024}. \citet{guo2018} themselves note that inference after model selection is generally not uniform. An invalid candidate whose bias is comparable to the bandwidth or smaller can pull the mode toward it and reduce the coverage of the interval. Proposition~\ref{p:boundary} in the supplement quantifies this loss for a bias of order $n^{-1/2}$.  When near-invalidity is plausible, a uniformly valid interval is preferable \citep{guo2023,kang2022}. Third, we give no theory for weak instruments. Our candidates are ratio estimators, so each instrument must be individually strong, and candidates with very little signal should be screened out or down-weighted. Penalized selection can make use of individually weak instruments \citep{lin2024}, and extending the smoothed mode to that regime is open. If the candidates are screened for strength, the plurality rule must hold among the candidates that remain because screening can break it even when it holds among all instruments \citep{lin2024}.

Several extensions are natural. First, the results are stated for independent observations, but the candidates enter the proofs only through Condition~\ref{c:clt}, and $\widehat\bSig$ only through its consistency. Under short-range dependence, such as mixing time series or increasing-domain spatial sampling, the candidates remain jointly asymptotically normal at rate $n^{1/2}$, and only the covariance estimator changes: an estimator that is consistent under autocorrelation or spatial dependence replaces the one for independent observations. A closed-form interval is especially useful there, because sample splitting and the bootstrap must account for the dependence. A single series cannot be split into independent pieces, and resampling requires more elaborate schemes such as the block bootstrap. An extension of the theory to inference under dependence would therefore be useful in spatio-temporal applications. A second extension lets the number of candidates grow with the sample, which changes the character of the limit. A third direction concerns efficiency.  With correlated candidates, as in one-sample IV, the voting weights are in general not the weights that minimize the variance, so the smoothed mode can be less efficient than two-stage least squares on the valid set. Improving its efficiency without selecting instruments is left for future work.

\section*{Acknowledgement}
The work was partly supported by grants from the National Institutes of Health and the Office of Naval Research. The authors acknowledge the use of Claude.ai for improving the exposition in some parts, code writing, and for some assistance with developing the theoretical results (some claims generated by the authors were proved with help from Claude). All code and proofs were independently verified by the authors, who take full responsibility for the content. 

\bibliographystyle{apalike}
\bibliography{ref}

\clearpage
\setcounter{section}{0}
\setcounter{subsection}{0}
\setcounter{equation}{0}
\setcounter{table}{0}
\setcounter{figure}{0}
\setcounter{theorem}{0}
\setcounter{lemma}{0}
\setcounter{condition}{0}
\setcounter{proposition}{0}
\setcounter{corollary}{0}
\setcounter{remark}{0}
\setcounter{example}{0}
\renewcommand{\thesection}{S\arabic{section}}
\renewcommand{\thesubsection}{\thesection.\arabic{subsection}}
\renewcommand{\theequation}{S\arabic{equation}}
\renewcommand{\thetable}{S\arabic{table}}
\renewcommand{\thefigure}{S\arabic{figure}}
\renewcommand{\thetheorem}{S\arabic{theorem}}
\renewcommand{\thelemma}{S\arabic{lemma}}
\renewcommand{\thecondition}{S\arabic{condition}}
\renewcommand{\theproposition}{S\arabic{proposition}}
\renewcommand{\thecorollary}{S\arabic{corollary}}
\renewcommand{\theremark}{S\arabic{remark}}
\renewcommand{\theexample}{S\arabic{example}}
\providecommand{\theHsection}{}
\providecommand{\theHsubsection}{}
\providecommand{\theHequation}{}
\providecommand{\theHtable}{}
\providecommand{\theHfigure}{}
\renewcommand{\theHsection}{supp.section.\arabic{section}}
\renewcommand{\theHsubsection}{%
  supp.section.\arabic{section}.subsection.\arabic{subsection}}
\renewcommand{\theHequation}{supp.equation.\arabic{equation}}
\renewcommand{\theHtable}{supp.table.\arabic{table}}
\renewcommand{\theHfigure}{supp.figure.\arabic{figure}}
\providecommand{\theHtheorem}{}
\providecommand{\theHlemma}{}
\providecommand{\theHcondition}{}
\providecommand{\theHproposition}{}
\providecommand{\theHcorollary}{}
\providecommand{\theHremark}{}
\providecommand{\theHexample}{}
\renewcommand{\theHtheorem}{supp.theorem.\arabic{theorem}}
\renewcommand{\theHlemma}{supp.lemma.\arabic{lemma}}
\renewcommand{\theHcondition}{supp.condition.\arabic{condition}}
\renewcommand{\theHproposition}{supp.proposition.\arabic{proposition}}
\renewcommand{\theHcorollary}{supp.corollary.\arabic{corollary}}
\renewcommand{\theHremark}{supp.remark.\arabic{remark}}
\renewcommand{\theHexample}{supp.example.\arabic{example}}
\begin{center}
{\Large\bfseries Supplementary Material}\\[6pt]
{\itshape
Selection-Free Inference for Mode-Based Estimators\\
under the Plurality Rule}
\if1\anon
\\[5pt]
{Anik Burman, Abhirup Datta and Elizabeth L. Ogburn}\\[4pt]
{\itshape
Department of Biostatistics, Johns Hopkins University}
\fi
\end{center}

\bigskip

This supplement is organized as follows. Section~\ref{app:second} gives the second-order
expansion of the mode (Proposition~\ref{p:second}). Section~\ref{app:fixed} contains the proofs of Propositions~\ref{p:lin}, \ref{p:weights} and~\ref{p:second} and of Theorems~\ref{t:main} and~\ref{t:infer}, which rest on three lemmas. Section~\ref{app:setup} shows that asymptotic linearity implies Condition~\ref{c:clt} and proves Propositions~\ref{p:iv} and~\ref{p:mr} for the instrumental variable and Mendelian randomization models. Section~\ref{app:masterstmt} shows that the results do not depend on the choice of kernel. Section~\ref{app:boundary} studies the effect of coverage for an invalid candidate whose bias is of order $n^{-1/2}$ (Proposition~\ref{p:boundary}). Section~\ref{s:rates} compares the smoothed mode with classical mode estimation (Proposition~\ref{p:voting}). Section~\ref{app:simstudy} describes the implementation of the simulation study of Section~\ref{s:sims}, and Section~\ref{ss:sim-split} compares reusing the sample with sample splitting.

Results, equations, tables and figures that first appear in the supplement are numbered
with the prefix S. Results from the main text keep their main-text numbers.

\section{The second-order expansion of the smoothed mode}\label{app:second}

In this section, we show that the $o_p(n^{-1/2})$ in Proposition~\ref{p:lin} admits an exact characterization, which tells us how the finite-sample error depends on the tuning parameters. Assume,
in addition to Conditions~\ref{c:clt}--\ref{c:band}, that $\K$ is six times
continuously differentiable near zero, as the Gaussian kernel is, and that the voting
weights admit the expansion $\hat{a}_k^*=a^*_k+n^{-1/2}\alpha_{k,n}$ with
$(\alpha_{k,n})_{k\le K}=O_p(1)$ jointly with $\bm\xi_n$.

\begin{proposition}[Second-order expansion]\label{p:second}
Under these conditions, with $Z_n=n^{1/2}(\hat\theta-\theta_0)$,
$\bar\xi_n=\sum_{k\in\V}w^*_k\xi_{k,n}$,
$\hat\mu_{3,n}=\sum_{k\in\V}w^*_k(\xi_{k,n}-\bar\xi_n)^3$ and
$\gamma_\K=\K''''(0)/\{6\K''(0)\}$,
$$
Z_n-\bar\xi_n
=\ \gamma_\K\,\frac{\hat\mu_{3,n}}{b_n^{2}}
\ +\ \frac{1}{n^{1/2}A_\V}\sum_{k\in\V}\alpha_{k,n}(\xi_{k,n}-\bar\xi_n)
\ +\ E_n
\ +\ O_p\!\big(b_n^{-4}+n^{-1}\big),
$$
where, with probability tending to one,
$|E_n|\le C\,\mm(\R\setminus\{0\})\,b_n\,\bar\K\{\Delta/(2h_n)\}$ for a constant $C$,
so that $E_n$ is superpolynomially small. 
\end{proposition}

Let us see what each term on the right-hand side of the above expansion means. The first is the old rule that the mode of a skewed
distribution sits to one side of its mean, here with an explicit coefficient
whose sign is that of $\gamma_\K$. For the Gaussian kernel with a derived value of $\gamma_\K=-1/2$, if the valid candidates happen to be skewed to the right, the mode sits below their average by $|\gamma_\K|\hat\mu_{3,n}/b_n^2$. This first correction term is random rather than a bias. It has mean zero in the limit, since the third central moment of a mean-zero Gaussian vector has mean zero. Its size is $b_n^{-2}=1/(nh_n^2)$, which for $h_n=cn^{-1/4}$ is of order $n^{-1/2}$. The second term is the cost of estimating the weights. It involves only how far each candidate is from the average. Under the assumptions of Proposition~\ref{p:second}, its contribution to $\hat\theta$ is
$O_p(n^{-1})$. The proposition says how large this second term is, and it does not have mean zero. Dependence between the
weight estimation error $\alpha_{k,n}$ and the candidate errors $\xi_{k,n}$, as with inverse-variance weights
computed from the same sample, can contribute to higher-order bias. This is the counterpart of
the familiar finite-sample bias of inverse-variance weighting. The third term is what arrives from the invalid candidates. At a fixed sample size, a larger bandwidth makes this term grow and the skewness term
shrink.

The last term, $O_p(b_n^{-4}+n^{-1})$, is the remainder. It has two parts, $b_n^{-4}$
and $n^{-1}$. Both parts are smaller than the skewness term
$\gamma_\K\hat\mu_{3,n}/b_n^2$ for every bandwidth allowed by
Condition~\ref{c:band}, since $b_n^{-4}\ll b_n^{-2}$ and $n^{-1}\ll b_n^{-2}$. In the
expansion, the weight term is of order $n^{-1/2}$. Whether $b_n^{-4}$ is smaller than
the weight term depends on the bandwidth exponent $\eta$. Since
$b_n^{-4}\asymp n^{4\eta-2}$, it is below $n^{-1/2}$ when $\eta<3/8$, of the same order
when $\eta=3/8$, and above it when $\eta>3/8$. At the proposed bandwidth
$h_n\propto n^{-1/4}$, both parts of the remainder are of order $n^{-1}$. The skewness
and weight terms are then of order $n^{-1/2}$ and dominate the remainder term.

With uniform voting weights, $\hat{a}_k^* = 1$, we have $\alpha_{k,n}=0$, $A_\V=p$ and
$w^*_k=1/p$, so $\bar\xi_n=p^{-1}\sum_{k\in\V}\xi_{k,n}$ and
$\hat\mu_{3,n}=p^{-1}\sum_{k\in\V}(\xi_{k,n}-\bar\xi_n)^3$. The expansion of
Proposition~\ref{p:second} then reduces to
$Z_n-\bar\xi_n=\gamma_\K\,\frac{\hat\mu_{3,n}}{b_n^{2}}+E_n+O_p(b_n^{-4}).$
Write $\bar\theta_\V=p^{-1}\sum_{k\in\V}\hat\theta_k$ for the average of the valid
candidates and $\hat m_{3,n}=p^{-1}\sum_{k\in\V}(\hat\theta_k-\bar\theta_\V)^3$ for
their third central moment. Since $Z_n-\bar\xi_n=n^{1/2}(\hat\theta-\bar\theta_\V)$ and
$\hat\mu_{3,n}=n^{3/2}\hat m_{3,n}$, we can write $\hat\theta$ as
$$
\hat\theta=\bar\theta_\V+\gamma_\K\,\frac{\hat m_{3,n}}{h_n^{2}}
+n^{-1/2}E_n+O_p(n^{-1/2}b_n^{-4}).
$$
Two things change from the general case. The weight term is gone, and the remainder
is $O_p(b_n^{-4})$ rather than $O_p(b_n^{-4}+n^{-1})$.

\section{Proofs of the main results}\label{app:fixed}

We first set up the notations that will be used throughout the proofs. For a sequence of
random variables, $\pto$ denotes convergence in probability and $\dto$ denotes weak
convergence. We will also use stochastic ordering notations throughout the proofs. For a
sequence of random variables $\{X_n\}$ and a sequence of positive real numbers $\{r_n\}$,
we say $X_n=O_p(r_n)$ if for all $\epsilon>0$ there exists an $M>0$ such that
$\Pr(|X_n/r_n|>M)<\epsilon$ for all $n$. Also, we say $X_n=o_p(r_n)$ if for all
$\epsilon>0$, $\Pr(|X_n/r_n|>\epsilon)\to0$. Throughout, every statement holds on an
event of probability tending to one. As in the main text, $\hat{a}_k^*$ denotes the known voting weight $a^*_k$ or a consistent estimate of it.

Recall from Condition~\ref{c:clt} that $\xi_{k,n}=n^{1/2}(\hat\theta_k-\theta_0-b_k)$,
i.e. $\hat\theta_k=\theta_0+b_k+n^{-1/2}\xi_{k,n}$, and from Condition~\ref{c:band} that
$b_n=n^{1/2}h_n$. Let us define:
$$
\varepsilon_n\coloneqq n^{-1/2}\max_{k\le K}|\xi_{k,n}|,\qquad
u_k(x)\coloneqq\frac{x-\hat\theta_k}{h_n},\qquad
Z_n\coloneqq n^{1/2}(\hat\theta-\theta_0),\qquad
v_n\coloneqq\frac{Z_n}{b_n}
$$
The $u_k$ of Section~\ref{ss:deriv} is $u_k(\hat\theta)$. Since $\bm\xi_n=O_p(1)$ by Condition~\ref{c:clt}, we have
$\varepsilon_n=O_p(n^{-1/2})$. Also, for $k\in\V$ we have $b_k=0$, and thus:
$$
\begin{aligned}
u_k(\theta_0) ={} & \frac{\theta_0-\hat\theta_k}{h_n}=-\frac{n^{-1/2}\xi_{k,n}}{h_n}
=-\frac{\xi_{k,n}}{b_n}\\
u_k(\hat\theta) ={} & \frac{(\hat\theta-\theta_0)-n^{-1/2}\xi_{k,n}}{h_n}
=\frac{Z_n-\xi_{k,n}}{b_n}
\end{aligned}
$$
Recall also that $\bar\K(T)=\sup_{|t|\ge T}\{|\K(t)|+|\K'(t)|+|\K''(t)|\}$, which is
nonincreasing in $T$ and tends to zero as $T\to\infty$ by Condition~\ref{c:kern}. We will
use the following two facts repeatedly. First, for a fixed $c>0$ and any $d_n\pto0$, on
the event $\{d_n\le c/2\}$, which has probability tending to one, we have:
\begin{equation}\label{eq:tailrule}
\bar\K\Big(\frac{c-d_n}{h_n}\Big)\ \le\ \bar\K\Big(\frac{c}{2h_n}\Big)=o(1)
\end{equation}
The inequality holds because $\bar\K$ is nonincreasing and $c-d_n\ge c/2$ on this event,
and the right-hand side is $o(1)$ as $h_n\to0$. Notice that the right-hand side is
deterministic, which is why $\bar\K$ is never evaluated at an argument that diverges only
in probability. Second, since $K$ is fixed and $\hat{a}_k^*\pto a^*_k\in(0,\infty)$, we have
$\min_k\hat{a}_k^*>0$ and $\sum_k\hat{a}_k^*=O_p(1)$.

\medskip\noindent\emph{Data-driven bandwidth.}
In the proofs below, the bandwidth $h_n$ is deterministic. Let us see why every statement
below continues to hold with $\hat h_n$ in place of $h_n$, where $\hat h_n$ is a
data-driven bandwidth such that $\hat h_n\asymp h_n$ in probability for an $h_n$ satisfying
Condition~\ref{c:band}. That is, for every $\varepsilon>0$ there are constants
$0<c_\varepsilon\le C_\varepsilon<\infty$ such that the event
$$
\mathcal H_n\coloneqq\big\{c_\varepsilon h_n\le\hat h_n\le C_\varepsilon h_n\big\}
$$
has $\liminf_n\Pr(\mathcal H_n)\ge1-\varepsilon$. This holds in particular when
$\hat h_n/h_n\pto1$. Fix $\varepsilon>0$. The proofs use only three
properties of the bandwidth, and on $\mathcal H_n$ each of them holds for $\hat h_n$.
First, as $\bar\K$ is nonincreasing and $\hat h_n\le C_\varepsilon h_n$, on the event
$\mathcal H_n\cap\{d_n\le c/2\}$ we have:
$$
\bar\K\Big(\frac{c-d_n}{\hat h_n}\Big)\ \le\ \bar\K\Big(\frac{c}{2\hat h_n}\Big)
\ \le\ \bar\K\Big(\frac{c}{2C_\varepsilon h_n}\Big)=o(1)
$$
i.e. \eqref{eq:tailrule} holds with $\bar\K\{c/(2C_\varepsilon h_n)\}$ on the right-hand side, which is
again deterministic. Second, as $\hat h_n\ge c_\varepsilon h_n$, we have:
$$
n^{1/2}\hat h_n\ \ge\ c_\varepsilon\,n^{1/2}h_n=c_\varepsilon b_n\to\infty
$$
Third, as $\hat h_n\le C_\varepsilon h_n$, we have:
$$
n^{1/2}\hat h_n\,\bar\K\Big(\frac{\Delta}{2C_\varepsilon h_n}\Big)
\ \le\ C_\varepsilon b_n\,\bar\K\Big(\frac{\Delta}{2C_\varepsilon h_n}\Big)\to0
$$
where the limit follows from Conditions~\ref{c:kern} and~\ref{c:band}, exactly as in
\eqref{eq:leak} below. No other property of the bandwidth is used. Each statement below
therefore holds for $\hat h_n$ outside an event whose probability is at most $\varepsilon$ in the
limit, and since $\varepsilon$ is arbitrary, it holds for $\hat h_n$. Also, observe that the
derivative weights \eqref{eq:w} hold $\hat h_n$ fixed, and Theorem~\ref{t:infer} needs
only $\hat{\bm w}\pto\bm w^*$.

\subsection{Localization}

\begin{lemma}\label{l:loc}
With probability tending to one $L_n$ has a unique maximizer $\hat\theta$, and
$Z_n=o_p(b_n)$, that is, $\hat\theta-\theta_0=o_p(h_n)$.
\end{lemma}

\begin{proof}
For the proof of this lemma, we will compare the height of $L_n$ at the truth $\theta_0$
with its height everywhere else. First we will show that $L_n(\theta_0)$ is at least
$\K(0)A_\V$ up to an $o_p(1)$ term (\textit{Step 0}), and that $L_n$ stays strictly below
this height outside a fixed neighborhood of $\theta_0$ (\textit{Step 1}). Then we will
show that any maximizer is within $o_p(h_n)$ of $\theta_0$ (\textit{Step 2}), and finally
that the maximizer is unique (\textit{Step 3}).

Let us first set up the notations for the invalid candidates. Let
$\beta_1,\dots,\beta_M$ be the distinct nonzero values among $b_1,\dots,b_K$, and for
$1\le m\le M$ define:
$$
\mathcal C_m\coloneqq\{1\le k\le K:b_k=\beta_m\},\qquad
A_m\coloneqq\sum_{k\in\mathcal C_m}a^*_k
$$
Since $\hat{a}_k^*\pto a^*_k$ for each $k$ and $K$ is fixed, we have
$\sum_{k\in\mathcal C_m}\hat{a}_k^*\pto A_m$. Note that, as $K$ is fixed,  Condition~\ref{c:margin} is equivalent
to the existence of a $c_0\in(0,1]$ such that $A_m\le(1-c_0)A_\V$ for every $m$, and that
the definition of $\Delta$ in \eqref{eq:gap} ensures $|\beta_m|\ge\Delta$ for every $m$. Let us also define
$\Delta'\coloneqq\min_{m\neq m'}|\beta_m-\beta_{m'}|$ to be the minimum distance between
two distinct $\beta_m$, with $\Delta'=\infty$ if $M\le1$. When $M=0$, every maximum over
$m$ below is zero and every sum over $k\notin\V$ is empty.

Before we start, let us see that $L_n$ always has a maximizer. Since $\K$ is strictly decreasing in $|t|$ and $\K(t)\to0$ as $|t|\to\infty$, we have $\K(t)>0$ for every $t$, and in particular $\K(0)>0$. Thus $L_n$ is continuous and positive, and $L_n(x)\to0$ as $|x|\to\infty$. Hence the set of maximizers of $L_n$ is nonempty and compact. Until \textit{Step 3}, $\hat\theta$ denotes an arbitrary measurable selection from this set.

\medskip\noindent\emph{Step 0 (height at the truth).}
We consider the valid and the invalid candidates separately. For the valid candidates, recall that $u_k(\theta_0)=-\xi_{k,n}/b_n$ for $k\in\V$. Since $\bm\xi_n=O_p(1)$ by
Condition~\ref{c:clt} and $b_n\to\infty$ by Condition~\ref{c:band}, we have:
$$
\max_{k\in\V}|u_k(\theta_0)|=\frac{1}{b_n}\max_{k\in\V}|\xi_{k,n}|\pto0
$$
As $\K$ is continuous, this implies $\K\{u_k(\theta_0)\}\pto\K(0)$ for every $k\in\V$.
Combining this with $\hat{a}_k^*\pto a^*_k$, we can say that:
\begin{equation}\label{eq:valid-truth}
\sum_{k\in\V}\hat{a}_k^*\K\{u_k(\theta_0)\}\pto\K(0)\sum_{k\in\V}a^*_k=\K(0)A_\V
\end{equation}
Now, for the invalid candidates, observe that for any $k\notin\V$:
$$
\begin{aligned}
|\theta_0-\hat\theta_k| ={} & \big|b_k+n^{-1/2}\xi_{k,n}\big|\\
\ge{} & |b_k|-n^{-1/2}|\xi_{k,n}|\\
\ge{} & \Delta-\varepsilon_n \quad \text{(using \eqref{eq:gap})}
\end{aligned}
$$
Thus $|u_k(\theta_0)|\ge(\Delta-\varepsilon_n)/h_n$, and using \eqref{eq:tailrule} with
$c=\Delta$ and $d_n=\varepsilon_n$, on the event $\{\varepsilon_n\le\Delta/2\}$ we have:
$$
\max_{k\notin\V}\big|\K\{u_k(\theta_0)\}\big|
\le\bar\K\Big(\frac{\Delta-\varepsilon_n}{h_n}\Big)
\le\bar\K\Big(\frac{\Delta}{2h_n}\Big)=o(1)
$$
Hence, we have:
$$
\Big|\sum_{k\notin\V}\hat{a}_k^*\K\{u_k(\theta_0)\}\Big|
\le\underbrace{\Big(\sum_{k\notin\V}\hat{a}_k^*\Big)}_{O_p(1)}\,
\underbrace{\bar\K\Big(\frac{\Delta}{2h_n}\Big)}_{o(1)}=o_p(1)
$$
Thus, combining this with \eqref{eq:valid-truth}, we have:
$$
L_n(\theta_0)=\underbrace{\sum_{k\in\V}\hat{a}_k^*\K\{u_k(\theta_0)\}}_{\pto\,\K(0)A_\V}
+\underbrace{\sum_{k\notin\V}\hat{a}_k^*\K\{u_k(\theta_0)\}}_{o_p(1)}
$$
which implies that:
\begin{equation}\label{eq:height}
L_n(\theta_0)\ \ge\ \K(0)A_\V+o_p(1)
\end{equation}

\medskip\noindent\emph{Step 1 (no maximizer outside a $\delta$-neighborhood).}
Fix $\delta$ such that:
\begin{equation}\label{eq:delta-choice}
0<\delta<\frac{\min(\Delta,\Delta')}{3}
\end{equation}
Recall that $\hat\theta_k=\theta_0+b_k+n^{-1/2}\xi_{k,n}$. Thus, for all $x\in\R$ and
$1\le k\le K$, we have:
\begin{equation}\label{eq:tri}
\begin{split}
\big|\,|x-\hat\theta_k|-|x-\theta_0-b_k|\,\big| \le{} & \big|\hat\theta_k-\theta_0-b_k\big|\\
={} & n^{-1/2}|\xi_{k,n}| \le \varepsilon_n
\end{split}
\end{equation}
Now fix any $x$ with $|x-\theta_0|\ge\delta$. We call an atom $\beta_m$ \emph{qualifying}
at $x$ if $|x-\theta_0-\beta_m|<\delta$. Notice that at most one atom can qualify at $x$.
In order to see that, suppose two distinct atoms $\beta_m$ and $\beta_{m'}$ both qualify at $x$.
Then:
$$
|\beta_m-\beta_{m'}|\le|x-\theta_0-\beta_m|+|x-\theta_0-\beta_{m'}|<2\delta<\Delta'
$$
where the last inequality is by the choice \eqref{eq:delta-choice}. This contradicts the
definition of $\Delta'$.

Now consider any candidate $k$ whose limit point $\theta_0+b_k$ is not within $\delta$ of
$x$, i.e. $|x-\theta_0-b_k|\ge\delta$. This covers every valid candidate, since $b_k=0$
for $k\in\V$ and $|x-\theta_0|\ge\delta$, and it also covers every invalid candidate
outside the qualifying atom. For such a $k$, \eqref{eq:tri} gives:
$$
|u_k(x)|=\frac{|x-\hat\theta_k|}{h_n}
\ge\frac{|x-\theta_0-b_k|-\varepsilon_n}{h_n}
\ge\frac{\delta-\varepsilon_n}{h_n}
$$
and thus, using \eqref{eq:tailrule} with $c=\delta$, on the event
$\{\varepsilon_n\le\delta/2\}$ we have:
\begin{equation}\label{eq:far-bound}
\big|\K\{u_k(x)\}\big|\le\bar\K\Big(\frac{\delta}{2h_n}\Big)
\end{equation}
For the candidates in the qualifying atom, if there is one, we use the bound
$\K\{u_k(x)\}\le\K(0)$. Denoting the qualifying atom at $x$ by $\mathcal C_{m(x)}$, with
$\mathcal C_{m(x)}=\emptyset$ if no atom qualifies at $x$, we have:
$$
\begin{aligned}
L_n(x) ={} & \sum_{k\in\mathcal C_{m(x)}}\hat{a}_k^*\K\{u_k(x)\}
+\sum_{k\notin\mathcal C_{m(x)}}\hat{a}_k^*\K\{u_k(x)\}\\
\le{} & \K(0)\sum_{k\in\mathcal C_{m(x)}}\hat{a}_k^*
+\Big(\sum_{k\notin\mathcal C_{m(x)}}\hat{a}_k^*\Big)\bar\K\Big(\frac{\delta}{2h_n}\Big)
\quad \text{(using \eqref{eq:far-bound})}\\
\le{} & \K(0)\max_{m}\sum_{k\in\mathcal C_m}\hat{a}_k^*
+\Big(\sum_{k\le K}\hat{a}_k^*\Big)\bar\K\Big(\frac{\delta}{2h_n}\Big)
\end{aligned}
$$
Observe that the right-hand side does not depend on $x$. Also, we have
$\max_m\sum_{k\in\mathcal C_m}\hat{a}_k^*\pto\max_mA_m\le(1-c_0)A_\V$, $\sum_{k\le K}\hat{a}_k^*=O_p(1)$
and $\bar\K\{\delta/(2h_n)\}=o(1)$. Thus, taking the supremum over $x$, we have:
\begin{equation}\label{eq:outside}
\sup_{|x-\theta_0|\ge\delta}L_n(x)\ \le\ \K(0)(1-c_0)A_\V+o_p(1)
\end{equation}
Combining Equations \eqref{eq:height} and \eqref{eq:outside} yields that:
$$
\begin{aligned}
L_n(\theta_0)-\sup_{|x-\theta_0|\ge\delta}L_n(x)
\ge{} & \K(0)A_\V-\K(0)(1-c_0)A_\V+o_p(1)\\
={} & c_0\K(0)A_\V+o_p(1)
\end{aligned}
$$
Since the gap $c_0\K(0)A_\V$ is a positive constant, we can say that:
$$
\Pr\Big\{L_n(\theta_0)>\sup_{|x-\theta_0|\ge\delta}L_n(x)\Big\}\to1
$$
Also, as $\hat\theta$ is a maximizer of $L_n$, we have $L_n(\hat\theta)\ge L_n(\theta_0)$,
and hence on this event $\hat\theta$ cannot lie in the set $\{x:|x-\theta_0|\ge\delta\}$.
This shows that $\Pr(|\hat\theta-\theta_0|<\delta)\to1$.

\medskip\noindent\emph{Step 2 ($Z_n=o_p(b_n)$).}
First we show that the invalid candidates do not contribute to $L_n$ inside the
$\delta$-neighborhood of $\theta_0$. For $|x-\theta_0|<\delta$ and $k\notin\V$, using
\eqref{eq:tri}, we have:
$$
\begin{aligned}
|x-\hat\theta_k| \ge{} & |x-\theta_0-b_k|-\varepsilon_n\\
\ge{} & |b_k|-|x-\theta_0|-\varepsilon_n\\
\ge{} & \Delta-\delta-\varepsilon_n
\end{aligned}
$$
Thus, using \eqref{eq:tailrule} with $c=\Delta-\delta$, uniformly on this neighborhood
we can write:
\begin{equation}\label{eq:validonly}
\begin{split}
L_n(x) ={} & \sum_{k\in\V}\hat{a}_k^*\K\{u_k(x)\}
+\underbrace{\sum_{k\notin\V}\hat{a}_k^*\K\{u_k(x)\}}_{\coloneqq R_n(x)}\\
\text{with}\quad \sup_{|x-\theta_0|<\delta}|R_n(x)| \le{} &
\Big(\sum_{k\notin\V}\hat{a}_k^*\Big)\bar\K\Big(\frac{\Delta-\delta}{2h_n}\Big)=o_p(1)
\end{split}
\end{equation}
Now fix any $\kappa>0$ and define:
\begin{equation}\label{eq:varsigma-choice}
\varsigma\coloneqq\frac{A_\V\{\K(0)-\K(\kappa/2)\}}{3}
\end{equation}
Since $\K$ is strictly decreasing in $|t|$, we have $\K(\kappa/2)<\K(0)$ and thus
$\varsigma>0$. Let us define the following four events:
$$
\begin{aligned}
\mathcal E_{1,n} \coloneqq{} & \Big\{\frac{1}{b_n}\max_{k\in\V}|\xi_{k,n}|\le\frac{\kappa}{2}\Big\}\\
\mathcal E_{2,n} \coloneqq{} & \big\{|\hat\theta-\theta_0|<\delta\big\}\\
\mathcal E_{3,n} \coloneqq{} & \Big\{\Big|\sum_{k\in\V}\hat{a}_k^*-A_\V\Big|\,\K(\kappa/2)
+\sup_{|x-\theta_0|<\delta}|R_n(x)|\le\varsigma\Big\}\\
\mathcal E_{4,n} \coloneqq{} & \big\{L_n(\theta_0)\ge\K(0)A_\V-\varsigma\big\}
\end{aligned}
$$
Each of these events has probability tending to one: $\mathcal E_{1,n}$ as seen in
\textit{Step 0}, $\mathcal E_{2,n}$ from \textit{Step 1}, $\mathcal E_{3,n}$ because
$\sum_{k\in\V}\hat{a}_k^*\pto A_\V$ together with \eqref{eq:validonly}, and $\mathcal E_{4,n}$ by
\eqref{eq:height}. Hence their intersection
$\mathcal E_n\coloneqq\mathcal E_{1,n}\cap\mathcal E_{2,n}\cap\mathcal E_{3,n}\cap\mathcal E_{4,n}$
also has probability tending to one.

We will show that on $\mathcal E_n$ we must have $|v_n|<\kappa$. Suppose on the contrary
that $|v_n|\ge\kappa$. Recall that $u_k(\hat\theta)=(Z_n-\xi_{k,n})/b_n=v_n-\xi_{k,n}/b_n$
for $k\in\V$. Then for every $k\in\V$, on $\mathcal E_{1,n}$ we have:
$$
|u_k(\hat\theta)|\ge|v_n|-\frac{|\xi_{k,n}|}{b_n}\ge|v_n|-\frac{\kappa}{2}\ge\frac{\kappa}{2}
$$
which implies $\K\{u_k(\hat\theta)\}\le\K(\kappa/2)$, as $\K$ is decreasing in $|t|$. Thus,
using \eqref{eq:validonly} at $x=\hat\theta$, which lies in the $\delta$-neighborhood on $\mathcal E_{2,n}$, we have:
$$
\begin{aligned}
L_n(\hat\theta) ={} & \sum_{k\in\V}\hat{a}_k^*\K\{u_k(\hat\theta)\}+R_n(\hat\theta)\\
\le{} & \Big(\sum_{k\in\V}\hat{a}_k^*\Big)\K(\kappa/2)+\sup_{|x-\theta_0|<\delta}|R_n(x)|\\
\le{} & A_\V\K(\kappa/2)+\Big|\sum_{k\in\V}\hat{a}_k^*-A_\V\Big|\,\K(\kappa/2)
+\sup_{|x-\theta_0|<\delta}|R_n(x)|\\
\le{} & A_\V\K(\kappa/2)+\varsigma \quad \text{(on $\mathcal E_{3,n}$)}\\
\overset{(*)}{<}{} & \K(0)A_\V-\varsigma\\
\le{} & L_n(\theta_0) \quad \text{(on $\mathcal E_{4,n}$)}
\end{aligned}
$$
Let us see why $(*)$ holds in the chain of inequalities above. By the choice
\eqref{eq:varsigma-choice}, we have $\K(0)A_\V-A_\V\K(\kappa/2)=3\varsigma>2\varsigma$,
which is exactly $(*)$. Thus $L_n(\hat\theta)<L_n(\theta_0)$, which contradicts the fact
that $\hat\theta$ maximizes $L_n$. Hence $|v_n|<\kappa$ on $\mathcal E_n$, and therefore:
$$
\Pr(|v_n|\ge\kappa)\le\Pr(\mathcal E_n^c)\to0
$$
Since $\kappa>0$ was arbitrary, this shows that $v_n=Z_n/b_n=o_p(1)$, i.e. $Z_n=o_p(b_n)$.

\medskip\noindent\emph{Step 3 (uniqueness).}
Recall that $\hat\theta$ was an arbitrary measurable selection from the set of
maximizers. In particular, \textit{Step 1} and \textit{Step 2} apply to the selection
that maximizes $|x-\theta_0|$ over this set, which is measurable by the measurable
maximum theorem. Thus every maximizer $x$ of $L_n$ satisfies $|x-\theta_0|=o_p(h_n)$.

Now we show that the maximizer is unique. Fix $\epsilon_0>0$ such that:
\begin{equation}\label{eq:eps0-choice}
\K''(t)\le\frac{\K''(0)}{2}\quad\text{for all }|t|\le\epsilon_0
\end{equation}
and let us define $B_n\coloneqq\{x:|x-\theta_0|\le\epsilon_0h_n/2\}$. From the previous
paragraph, $B_n$ contains every maximizer with probability tending to one. Now fix any
$x\in B_n$. First, for $k\in\V$, we have:
$$
|u_k(x)|=\frac{\big|x-\theta_0-n^{-1/2}\xi_{k,n}\big|}{h_n}
\le\frac{|x-\theta_0|}{h_n}+\frac{\varepsilon_n}{h_n}
\le\frac{\epsilon_0}{2}+\frac{\varepsilon_n}{h_n}
$$
Since $\varepsilon_n/h_n=\max_{k\le K}|\xi_{k,n}|/b_n\pto0$, the right-hand side is at
most $\epsilon_0$ with probability tending to one, and then by the choice
\eqref{eq:eps0-choice}, $\K''\{u_k(x)\}\le\K''(0)/2$. Second, for $k\notin\V$, using
\eqref{eq:tri}, we have:
$$
|x-\hat\theta_k|\ge|b_k|-|x-\theta_0|-\varepsilon_n
\ge\Delta-\underbrace{\Big(\frac{\epsilon_0h_n}{2}+\varepsilon_n\Big)}_{\coloneqq d_n\pto0}
$$
and thus \eqref{eq:tailrule} with $c=\Delta$ and this $d_n$ gives
$|\K''\{u_k(x)\}|\le\bar\K\{\Delta/(2h_n)\}=o(1)$. Neither of the two bounds depends on
the choice of $x\in B_n$. Hence, noting that
$h_n^2L_n''(x)=\sum_{k\le K}\hat{a}_k^*\K''\{u_k(x)\}$, uniformly on $B_n$ we have:
$$
\begin{aligned}
h_n^2L_n''(x) ={} & \sum_{k\in\V}\hat{a}_k^*\K''\{u_k(x)\}+\sum_{k\notin\V}\hat{a}_k^*\K''\{u_k(x)\}\\
\le{} & \Big(\sum_{k\in\V}\hat{a}_k^*\Big)\frac{\K''(0)}{2}
+\Big(\sum_{k\notin\V}\hat{a}_k^*\Big)\bar\K\Big(\frac{\Delta}{2h_n}\Big)\\
={} & \Big(\sum_{k\in\V}\hat{a}_k^*\Big)\frac{\K''(0)}{2}+o_p(1)
\end{aligned}
$$
The limit of the right-hand side is $A_\V\K''(0)/2$, which is negative as $\K''(0)<0$.
So $L_n$ is strictly concave on $B_n$ with probability tending to one, and hence the
maximizer is unique. This completes the proof of Lemma~\ref{l:loc}.
\end{proof}

\subsection{Implicit-function structure}

\begin{lemma}\label{l:ift}
Let $F(t;\bm\vartheta)=\sum_k\hat{a}_k^*\K'\{(t-\vartheta_k)/h_n\}$, so that
$F(\hat\theta;\hat{\bm\theta})=0$. Then $F$ is continuously differentiable, and
\begin{equation}\label{eq:curvA}
h_n\,\partial_tF(\hat\theta;\hat{\bm\theta})
=\sum_{k\le K}\hat{a}_k^*\K''\{u_k(\hat\theta)\}\ \pto\ \K''(0)A_\V<0.
\end{equation}
With probability tending to one,
the maximizer is a $C^1$ function of the candidate vector on a neighborhood of
$\hat{\bm\theta}$, with the voting weights and the bandwidth held fixed; its partial
derivatives are the $\hat w_k$ of \eqref{eq:w}; and $\sum_k\hat w_k=1$.
\end{lemma}

\begin{proof}
We prove the claims of the lemma in five parts, which we refer to as parts (a) to (e).

\medskip\noindent\emph{Part (a) ($F$ is continuously differentiable and
$F(\hat\theta;\hat{\bm\theta})=0$).}
Since $\K$ is twice continuously differentiable by Condition~\ref{c:kern}, $F$ is
continuously differentiable. Now, differentiating $L_n$ in \eqref{eq:est}, we have:
$$
L_n'(t)=\frac{1}{h_n}\sum_{k\le K}\hat{a}_k^*\K'\Big(\frac{t-\hat\theta_k}{h_n}\Big)
=\frac{1}{h_n}F(t;\hat{\bm\theta})
$$
Recall from the proof of Lemma~\ref{l:loc} that $L_n$ always has a maximizer $\hat\theta$,
and it is an interior point, as $L_n$ is defined on the whole of $\R$. Thus
$L_n'(\hat\theta)=0$, i.e. $F(\hat\theta;\hat{\bm\theta})=0$.

\medskip\noindent\emph{Part (b) (the curvature at the maximizer).}
Differentiating $F$ with respect to $t$ and evaluating at
$(\hat\theta;\hat{\bm\theta})$, we have:
$$
h_n\,\partial_tF(\hat\theta;\hat{\bm\theta})
=\sum_{k\in\V}\hat{a}_k^*\K''\{u_k(\hat\theta)\}+\sum_{k\notin\V}\hat{a}_k^*\K''\{u_k(\hat\theta)\}
$$
We consider the valid and the invalid candidates separately. First, for $k\in\V$, recall
that $u_k(\hat\theta)=(Z_n-\xi_{k,n})/b_n$. From Lemma~\ref{l:loc} we have
$Z_n=o_p(b_n)$, and $\xi_{k,n}/b_n=o_p(1)$ as $\xi_{k,n}=O_p(1)$ and $b_n\to\infty$. Thus
$u_k(\hat\theta)=o_p(1)$, and as $\K''$ is continuous, we can say that:
\begin{equation}\label{eq:curv-valid}
\K''\{u_k(\hat\theta)\}\pto\K''(0)\quad\text{for every }k\in\V
\end{equation}
Second, for $k\notin\V$, observe that:
$$
\begin{aligned}
|\hat\theta-\hat\theta_k| ={} & \big|(\hat\theta-\theta_0)-b_k-n^{-1/2}\xi_{k,n}\big|\\
\ge{} & |b_k|-|\hat\theta-\theta_0|-n^{-1/2}|\xi_{k,n}|\\
\ge{} & \Delta-\underbrace{\big(|\hat\theta-\theta_0|+\varepsilon_n\big)}_{\coloneqq d_n}
\end{aligned}
$$
where $d_n\pto0$ from Lemma~\ref{l:loc}. Thus, on the event $\{d_n\le\Delta/2\}$, which
has probability tending to one, for every $k\notin\V$ we have:
\begin{equation}\label{eq:u-invalid}
|u_k(\hat\theta)|\ge\frac{\Delta-d_n}{h_n}\ge\frac{\Delta}{2h_n}
\end{equation}
and using \eqref{eq:tailrule} with $c=\Delta$, we have:
\begin{equation}\label{eq:curv-invalid}
\big|\K''\{u_k(\hat\theta)\}\big|\le\bar\K\Big(\frac{\Delta}{2h_n}\Big)=o(1)
\quad\text{for every }k\notin\V
\end{equation}
Combining \eqref{eq:curv-valid} and \eqref{eq:curv-invalid} with $\hat{a}_k^*\pto a^*_k$, we
have:
$$
h_n\,\partial_tF(\hat\theta;\hat{\bm\theta})
=\underbrace{\sum_{k\in\V}\hat{a}_k^*\K''\{u_k(\hat\theta)\}}_{\pto\,\K''(0)A_\V}
+\underbrace{\sum_{k\notin\V}\hat{a}_k^*\K''\{u_k(\hat\theta)\}}_{o_p(1)}
\pto\K''(0)A_\V
$$
which is \eqref{eq:curvA}. The limit is negative because $\K''(0)<0<A_\V$. In
particular, $\partial_tF(\hat\theta;\hat{\bm\theta})\ne0$ with probability tending to
one. As the denominator of \eqref{eq:w} is exactly
$h_n\,\partial_tF(\hat\theta;\hat{\bm\theta})$, this means that the $\hat w_k$ are well
defined.

\medskip\noindent\emph{Part (c) (the implicit function).}
On the event of part (b), we have $F(\hat\theta;\hat{\bm\theta})=0$ and
$\partial_tF(\hat\theta;\hat{\bm\theta})\ne0$, and $F$ is continuously differentiable
from part (a). Thus the implicit function theorem ensures that there exist an open
neighborhood of $\hat{\bm\theta}$ and a continuously differentiable map $g$ on it such
that:
\begin{equation}\label{eq:ift}
g(\hat{\bm\theta})=\hat\theta,\qquad
F\{g(\bm\vartheta);\bm\vartheta\}=0,\qquad
\frac{\partial g}{\partial\vartheta_k}
=-\frac{\partial_{\vartheta_k}F}{\partial_tF}
\end{equation}

\medskip\noindent\emph{Part (d) (the branch $g$ is the maximizer).}
Let us define:
$$
\sigma_n\coloneqq\frac{h_n}{\log n},\qquad
N_n\coloneqq\Big\{\bm\vartheta:\max_{k\le K}|\vartheta_k-\hat\theta_k|<\sigma_n\Big\}
$$
where $N_n$ is intersected with the neighborhood in part (c). For $\bm\vartheta\in N_n$,
we denote the objective function computed from the candidate vector $\bm\vartheta$ by:
$$
L_n^{\bm\vartheta}(x)\coloneqq\sum_{k\le K}\hat{a}_k^*\K\Big(\frac{x-\vartheta_k}{h_n}\Big),
\qquad\text{so that}\quad
(L_n^{\bm\vartheta})'(x)=\frac{1}{h_n}F(x;\bm\vartheta)
$$
Writing $\vartheta_k=\theta_0+b_k+\zeta_k$, for every $k\le K$ we have:
$$
\begin{aligned}
|\zeta_k| ={} & |\vartheta_k-\theta_0-b_k|\\
\le{} & |\vartheta_k-\hat\theta_k|+|\hat\theta_k-\theta_0-b_k|\\
\le{} & \underbrace{\sigma_n+\varepsilon_n}_{\coloneqq\varepsilon_n'}
\end{aligned}
$$
Also, observe that:
$$
\varepsilon_n'\pto0\qquad\text{and}\qquad
\frac{\varepsilon_n'}{h_n}=\frac{1}{\log n}+\frac{\varepsilon_n}{h_n}\pto0
$$
These two properties are all that \textit{Steps 0--3} of the proof of
Lemma~\ref{l:loc} use of the perturbations, and every bound there depends on the
candidate vector only through $\max_k|\zeta_k|$. In order to see that, notice that
\textit{Step 0}, \textit{Step 1} and \textit{Step 3} are pathwise inequalities in
$\varepsilon_n'$. Also, \textit{Step 2} can be run for
$\sup_{\bm\vartheta\in N_n}|v_n(\bm\vartheta)|$, with its four events defined through
$\varepsilon_n'$ and $\sup_{\bm\vartheta\in N_n}\sup|R_n^{\bm\vartheta}|$, and it then
excludes $|v_n(\bm\vartheta)|\ge\kappa$ for every $\bm\vartheta\in N_n$ at once. Here
$v_n(\bm\vartheta)$ and $R_n^{\bm\vartheta}$ denote $v_n$ and $R_n$ computed from the
candidate vector $\bm\vartheta$.

Hence, on a single event of probability tending to one, the following holds for every
$\bm\vartheta\in N_n$: $L_n^{\bm\vartheta}$ has a unique maximizer, this maximizer lies
in $B_n$, and $L_n^{\bm\vartheta}$ is strictly concave on $B_n$. Thus this maximizer is
the unique zero of $F(\cdot;\bm\vartheta)$ in $B_n$.

Now, as $g(\hat{\bm\theta})=\hat\theta$ lies in the interior of $B_n$ and $g$ is
continuous, we can shrink $N_n$, if needed, so that $g(\bm\vartheta)\in B_n$ for every
$\bm\vartheta\in N_n$. From \eqref{eq:ift}, $g(\bm\vartheta)$ is a zero of
$F(\cdot;\bm\vartheta)$ in $B_n$, and we have just seen that the only such zero is the
maximizer. This shows that:
$$
g(\bm\vartheta)=\argmax_{x\in\R}L_n^{\bm\vartheta}(x)
\quad\text{for every }\bm\vartheta\in N_n
$$
i.e. the map $\bm\vartheta\mapsto\argmax L_n^{\bm\vartheta}$ coincides with $g$ on $N_n$.

\medskip\noindent\emph{Part (e) (the partial derivatives are the $\hat w_k$).}
Differentiating $F(t;\bm\vartheta)=\sum_{l\le K}\hat{a}_l^*\K'\{(t-\vartheta_l)/h_n\}$, we have:
$$
\partial_{\vartheta_k}F(t;\bm\vartheta)
=-\frac{\hat{a}_k^*}{h_n}\K''\Big(\frac{t-\vartheta_k}{h_n}\Big),
\qquad
\partial_tF(t;\bm\vartheta)
=\frac{1}{h_n}\sum_{l\le K}\hat{a}_l^*\K''\Big(\frac{t-\vartheta_l}{h_n}\Big)
$$
Thus, evaluating the ratio in \eqref{eq:ift} at $(\hat\theta;\hat{\bm\theta})$, we have:
$$
\begin{aligned}
\frac{\partial g}{\partial\vartheta_k}(\hat{\bm\theta})
={} & -\frac{\partial_{\vartheta_k}F(\hat\theta;\hat{\bm\theta})}
{\partial_tF(\hat\theta;\hat{\bm\theta})}\\
={} & \frac{(\hat{a}_k^*/h_n)\,\K''\{u_k(\hat\theta)\}}
{(1/h_n)\sum_{l\le K}\hat{a}_l^*\K''\{u_l(\hat\theta)\}}\\
={} & \frac{\hat{a}_k^*\K''\{u_k(\hat\theta)\}}{\sum_{l\le K}\hat{a}_l^*\K''\{u_l(\hat\theta)\}}
=\hat w_k \quad \text{(see \eqref{eq:w})}
\end{aligned}
$$
Also, as the numerators sum to the denominator, we have:
$$
\sum_{k\le K}\hat w_k
=\frac{\sum_{k\le K}\hat{a}_k^*\K''\{u_k(\hat\theta)\}}{\sum_{l\le K}\hat{a}_l^*\K''\{u_l(\hat\theta)\}}=1
$$
This completes the proof of Lemma~\ref{l:ift}.
\end{proof}

\begin{proof}[Proof of Proposition~\ref{p:weights}]
First we show that the derivative weights are well defined. From part (b) of the proof of
Lemma~\ref{l:ift}, the denominator of \eqref{eq:w} is nonzero with probability tending to
one, so each $\hat w_k$ is well defined. Also, recall from parts (d) and (e) of Lemma~\ref{l:ift} that, with probability
tending to one and with the voting weights and the bandwidth held fixed, the maximizer is
a continuously differentiable function of the candidate vector on a neighborhood of
$\hat{\bm\theta}$, its partial derivatives are the $\hat w_k$ of \eqref{eq:w}, and
$\sum_{k\le K}\hat w_k=1$. Together with the uniqueness of the maximizer from
\textit{Step 3} of the proof of Lemma~\ref{l:loc}, this justifies the differentiation that leads to \eqref{eq:w}.

Next, for the convergence $\hat w_k\pto w^*_k$, we look at the numerator and the denominator of \eqref{eq:w} separately.
From \eqref{eq:curv-valid} and \eqref{eq:curv-invalid} in Lemma~\ref{l:ift}(b), together
with $\hat{a}_k^*\pto a^*_k$, for the numerator we have:
$$
\hat{a}_k^*\K''\{u_k(\hat\theta)\}\pto
\begin{cases}
a^*_k\K''(0) & \text{if }k\in\V\\
0 & \text{if }k\notin\V
\end{cases}
$$
Also, from \eqref{eq:curvA}, the denominator of \eqref{eq:w} converges in probability to
$\K''(0)A_\V\ne0$. Thus, for $k\in\V$, we have:
$$
\hat w_k=\frac{\hat{a}_k^*\K''\{u_k(\hat\theta)\}}{\sum_{l\le K}\hat{a}_l^*\K''\{u_l(\hat\theta)\}}
\pto\frac{a^*_k\K''(0)}{\K''(0)A_\V}=\frac{a^*_k}{A_\V}=w^*_k
$$
and for $k\notin\V$, we have $\hat w_k\pto0=w^*_k$. This proves the convergence stated in the proposition.

Finally, we show the rate for $k\notin\V$ stated in Section~\ref{ss:deriv}. From
\eqref{eq:curv-invalid}, for $k\notin\V$ the numerator of \eqref{eq:w} satisfies
$|\hat{a}_k^*\K''\{u_k(\hat\theta)\}|\le \hat{a}_k^*\bar\K\{\Delta/(2h_n)\}$, while the denominator
converges to a nonzero constant. This means
$\hat w_k=O_p[\bar\K\{\Delta/(2h_n)\}]$, and by Conditions~\ref{c:kern}
and~\ref{c:band}, $\bar\K\{\Delta/(2h_n)\}=o(n^{-q})$ for every $q>0$.
\end{proof}

\subsection{Linearization}

\begin{lemma}\label{l:lin}
$Z_n=\sum_{k\in\V}w^*_k\xi_{k,n}+o_p(1)$, where $w^*_k=a^*_k/A_\V$ for $k\in\V$; in
particular $Z_n=O_p(1)$.
\end{lemma}

\begin{proof}
For the proof of this lemma, we will use the first-order condition
$F(\hat\theta;\hat{\bm\theta})=0$ from Lemma~\ref{l:ift}. First we will show that the
invalid candidates contribute a negligible amount to this condition (\textit{Step 1}).
Then we will expand the contribution of the valid candidates (\textit{Step 2}) and solve
the resulting equation for $Z_n$ (\textit{Step 3}), and finally we will replace the
estimated weights by their limits (\textit{Step 4}).

Let us denote $u_{k,n}\coloneqq u_k(\hat\theta)$. By Lemma~\ref{l:ift}(a), the
first-order condition holds, i.e. $\sum_{k\le K}\hat{a}_k^*\K'(u_{k,n})=0$. We split it over
$\V$ and its complement as:
\begin{equation}\label{eq:foc}
\sum_{k\in\V}\hat{a}_k^*\K'(u_{k,n})=-\Lambda_n,\qquad
\Lambda_n\coloneqq\sum_{k\notin\V}\hat{a}_k^*\K'(u_{k,n})
\end{equation}

\medskip\noindent\emph{Step 1 (the leakage).}
Let us define $T_n\coloneqq\Delta/(2h_n)$. From \eqref{eq:u-invalid} in
Lemma~\ref{l:ift}(b), we have $|u_{k,n}|\ge T_n$ for every $k\notin\V$ with probability
tending to one. Thus, by the definition of $\bar\K$, we have:
$$
|\Lambda_n|\le\sum_{k\notin\V}\hat{a}_k^*\big|\K'(u_{k,n})\big|
\le\underbrace{\Big(\sum_{k\notin\V}\hat{a}_k^*\Big)}_{O_p(1)}\bar\K(T_n)
$$
Now, by Condition~\ref{c:band}, we have $T_n\asymp n^{\eta}$, and by
Condition~\ref{c:kern}, $T_n^q\,\bar\K(T_n)\to0$ for every $q>0$, which means
$\bar\K(T_n)=o(n^{-\eta q})$ for every $q>0$. Also, $b_n=n^{1/2}h_n\le n^{1/2}$ for large
$n$, as $h_n\to0$. Thus, choosing $q>1/(2\eta)$, we have:
$$
\begin{aligned}
b_n|\Lambda_n| \le{} & n^{1/2}\cdot O_p(1)\cdot o\big(n^{-\eta q}\big)\\
={} & o_p\big(n^{1/2-\eta q}\big)=o_p(1) \quad \text{(as $\eta q>1/2$)}
\end{aligned}
$$
which means that:
\begin{equation}\label{eq:leak}
b_n\Lambda_n=o_p(1)
\end{equation}
This is the only point in the proof of Theorem~\ref{t:main} at which the polynomial form
of the bandwidth and the full strength of the tail condition are used. Elsewhere the
leakage is multiplied by a bounded quantity and $\bar\K(T)\to0$ suffices.

\medskip\noindent\emph{Step 2 (expansion of the valid part).}
Let us define the function:
$$
\varrho(u)\coloneqq
\begin{cases}
\dfrac{\K'(u)}{u}-\K''(0) & \text{if }u\ne0\\[6pt]
0 & \text{if }u=0
\end{cases}
$$
Since $\K'(0)=0$ and $\K'$ is differentiable at $0$, we have $\K'(u)/u\to\K''(0)$ as
$u\to0$. Thus $\varrho$ is continuous at $0$, and for every $u\in\R$ we can write:
\begin{equation}\label{eq:rho-identity}
\K'(u)=\{\K''(0)+\varrho(u)\}\,u
\end{equation}
Now, for $k\in\V$, recall that $u_{k,n}=(Z_n-\xi_{k,n})/b_n$. From Lemma~\ref{l:loc}, we
have:
$$
\max_{k\in\V}|u_{k,n}|\le\frac{|Z_n|+\max_{k\le K}|\xi_{k,n}|}{b_n}=o_p(1)
$$
Substituting \eqref{eq:rho-identity} into the left-hand side of \eqref{eq:foc}, we have:
$$
\begin{aligned}
\sum_{k\in\V}\hat{a}_k^*\K'(u_{k,n}) ={} & \sum_{k\in\V}\hat{a}_k^*\{\K''(0)+\varrho(u_{k,n})\}\,u_{k,n}\\
={} & \frac{1}{b_n}\sum_{k\in\V}\hat{a}_k^*\{\K''(0)+\varrho(u_{k,n})\}(Z_n-\xi_{k,n})
\end{aligned}
$$
Thus, multiplying \eqref{eq:foc} by $b_n$, we have:
\begin{equation}\label{eq:expand}
\sum_{k\in\V}\hat{a}_k^*\{\K''(0)+\varrho(u_{k,n})\}(Z_n-\xi_{k,n})=-b_n\Lambda_n
\end{equation}

\medskip\noindent\emph{Step 3 (solving for $Z_n$).}
Let us define:
$$
S_a\coloneqq\sum_{k\in\V}\hat{a}_k^*,\qquad
\bar\xi^{(a)}_n\coloneqq\frac{1}{S_a}\sum_{k\in\V}\hat{a}_k^*\xi_{k,n},\qquad
r_n\coloneqq\max_{k\in\V}|\varrho(u_{k,n})|
$$
Notice that $S_a\pto A_\V>0$ and $\bar\xi^{(a)}_n=O_p(1)$. Also, $r_n\pto0$, since
$\max_{k\in\V}|u_{k,n}|=o_p(1)$ from \textit{Step 2} and $\varrho$ is continuous at $0$
with $\varrho(0)=0$. Using $\sum_{k\in\V}\hat{a}_k^*(Z_n-\xi_{k,n})=S_a(Z_n-\bar\xi^{(a)}_n)$,
the left-hand side of \eqref{eq:expand} can be written as:
$$
\begin{aligned}
& \sum_{k\in\V}\hat{a}_k^*\{\K''(0)+\varrho(u_{k,n})\}(Z_n-\xi_{k,n})\\
={} & \K''(0)\sum_{k\in\V}\hat{a}_k^*(Z_n-\xi_{k,n})
+\sum_{k\in\V}\hat{a}_k^*\varrho(u_{k,n})(Z_n-\xi_{k,n})\\
={} & \K''(0)S_a\big(Z_n-\bar\xi^{(a)}_n\big)
+\sum_{k\in\V}\hat{a}_k^*\varrho(u_{k,n})(Z_n-\xi_{k,n})
\end{aligned}
$$
Thus, rearranging \eqref{eq:expand}, we have:
\begin{equation}\label{eq:solveZ}
Z_n-\bar\xi^{(a)}_n
=-\frac{1}{\K''(0)S_a}\Big\{\sum_{k\in\V}\hat{a}_k^*\varrho(u_{k,n})(Z_n-\xi_{k,n})
+b_n\Lambda_n\Big\}
\end{equation}
Next, we bound the right-hand side of \eqref{eq:solveZ}. Notice that for every
$k\in\V$:
$$
|Z_n-\xi_{k,n}|\le\big|Z_n-\bar\xi^{(a)}_n\big|
+\underbrace{\big|\bar\xi^{(a)}_n\big|+\max_{l\le K}|\xi_{l,n}|}_{\coloneqq M_n=O_p(1)}
$$
Defining $C_n\coloneqq r_n/|\K''(0)|\pto0$, we have:
$$
\begin{aligned}
\big|Z_n-\bar\xi^{(a)}_n\big|
\le{} & \frac{1}{|\K''(0)|S_a}\Big\{\sum_{k\in\V}\hat{a}_k^*|\varrho(u_{k,n})|\,|Z_n-\xi_{k,n}|
+b_n|\Lambda_n|\Big\}\\
\le{} & \frac{r_n}{|\K''(0)|S_a}\sum_{k\in\V}\hat{a}_k^*\Big\{\big|Z_n-\bar\xi^{(a)}_n\big|+M_n\Big\}
+\frac{b_n|\Lambda_n|}{|\K''(0)|S_a}\\
={} & C_n\Big\{\big|Z_n-\bar\xi^{(a)}_n\big|+M_n\Big\}+\frac{b_n|\Lambda_n|}{|\K''(0)|S_a}
\end{aligned}
$$
Now consider the event $\{C_n\le1/2\}\cap\{S_a\ge A_\V/2\}$, which has probability
tending to one. On this event, moving the term $C_n|Z_n-\bar\xi^{(a)}_n|$ to the
left-hand side, we have:
$$
\begin{aligned}
\frac12\big|Z_n-\bar\xi^{(a)}_n\big| \le{} & (1-C_n)\big|Z_n-\bar\xi^{(a)}_n\big|
\le C_nM_n+\frac{b_n|\Lambda_n|}{|\K''(0)|S_a}\\
\implies \big|Z_n-\bar\xi^{(a)}_n\big| \le{} &
2\,\underbrace{C_n}_{o_p(1)}\;\underbrace{M_n}_{O_p(1)}
+\frac{4\,b_n|\Lambda_n|}{|\K''(0)|A_\V}=o_p(1)
\end{aligned}
$$
where the last term is $o_p(1)$ by \eqref{eq:leak}. Hence, we have:
\begin{equation}\label{eq:Z-xia}
Z_n=\bar\xi^{(a)}_n+o_p(1)=O_p(1)
\end{equation}

\medskip\noindent\emph{Step 4 (limiting weights).}
Since $\hat{a}_k^*\pto a^*_k$ and $S_a\pto A_\V$, we have $\hat{a}_k^*/S_a\pto a^*_k/A_\V=w^*_k$ for
every $k\in\V$. Thus, as $\xi_{k,n}=O_p(1)$, we have:
$$
\bar\xi^{(a)}_n-\sum_{k\in\V}w^*_k\xi_{k,n}
=\sum_{k\in\V}\underbrace{\Big(\frac{\hat{a}_k^*}{S_a}-w^*_k\Big)}_{o_p(1)}
\underbrace{\xi_{k,n}}_{O_p(1)}=o_p(1)
$$
Combining this with \eqref{eq:Z-xia}, we have:
$$
Z_n=\sum_{k\in\V}w^*_k\xi_{k,n}+o_p(1)
$$
and in particular $Z_n=O_p(1)$. This completes the proof of Lemma~\ref{l:lin}.
\end{proof}

\subsection{Proofs of Proposition \ref{p:lin} and Theorems \ref{t:main} and \ref{t:infer}}

\begin{proof}[Proof of Proposition~\ref{p:lin}]
From Lemma~\ref{l:loc}, the maximizer in \eqref{eq:est} is unique with probability
tending to one. For the representation, recall that $Z_n=n^{1/2}(\hat\theta-\theta_0)$
and that $\xi_{k,n}=n^{1/2}(\hat\theta_k-\theta_0)$ for $k\in\V$, as $b_k=0$. Thus, from
Lemma~\ref{l:lin}, we have:
$$
\begin{aligned}
n^{1/2}(\hat\theta-\theta_0) ={} &
\sum_{k\in\V}w^*_k\,n^{1/2}(\hat\theta_k-\theta_0)+o_p(1)\\
\implies \hat\theta-\theta_0 ={} &
\sum_{k\in\V}w^*_k(\hat\theta_k-\theta_0)+o_p(n^{-1/2})\\
\implies \hat\theta ={} & \sum_{k\in\V}w^*_k\hat\theta_k+o_p(n^{-1/2})
\end{aligned}
$$
where the last step uses $\sum_{k\in\V}w^*_k=\sum_{k\in\V}a^*_k/A_\V=1$. This completes
the proof of the proposition. Corollary~\ref{c:average} is the case $a^*_k=1$ for every $k$, for which $A_\V=p$ and $w^*_k=1/p$ for $k\in\V$.
\end{proof}

\begin{proof}[Proof of Theorem~\ref{t:main}]
Recall that $w^*_k=0$ for $k\notin\V$. Thus, from Proposition~\ref{p:lin}, we have:
$$
Z_n=\sum_{k\in\V}w^*_k\xi_{k,n}+o_p(1)=\bm w^{*\top}\bm\xi_n+o_p(1)
$$
By Condition~\ref{c:clt}, $\bm\xi_n\dto N(0,\bSig)$. Thus, using the continuous mapping
theorem on the linear map $\bm x\mapsto\bm w^{*\top}\bm x$, we have:
$$
\bm w^{*\top}\bm\xi_n\dto N\big(0,\bm w^{*\top}\bSig\bm w^*\big)=N(0,\tau^2)
$$
Hence, by Slutsky's theorem, the $o_p(1)$ remainder does not change the limit, and we
have:
$$
n^{1/2}(\hat\theta-\theta_0)=Z_n\dto N(0,\tau^2)
$$
This completes the proof of the theorem.

For Corollary~\ref{cor:uniform}, with uniform voting weights we have $a^*_k\equiv1$ and $A_\V=p$, which means
$\bm w^*=p^{-1}\bm1_\V$ and thus $\tau^2=p^{-2}\bm1_\V^\top\bSig\bm1_\V$.
\end{proof}

\begin{proof}[Proof of Theorem~\ref{t:infer}]
First we show that $\hat\tau^2\pto\tau^2$. By Proposition~\ref{p:weights}, we have
$\hat{\bm w}\pto\bm w^*$, and by the assumption of the theorem, $\widehat\bSig\pto\bSig$.
Thus, using the continuous mapping theorem, we have:
$$
\hat\tau^2=\hat{\bm w}^\top\widehat\bSig\hat{\bm w}\pto\bm w^{*\top}\bSig\bm w^*=\tau^2
$$
This part does not use $\tau^2>0$.

Next, we show the coverage statement, for which we assume in addition that $\tau^2>0$. Recall that
$I_n=\hat\theta\pm z_{1-\alpha/2}\,\hat\tau/n^{1/2}$. Thus, we have:
$$
\begin{aligned}
\Pr(\theta_0\in I_n) ={} &
\Pr\Big(|\hat\theta-\theta_0|\le z_{1-\alpha/2}\,\frac{\hat\tau}{n^{1/2}}\Big)\\
={} & \Pr\Big(\Big|\frac{n^{1/2}(\hat\theta-\theta_0)}{\hat\tau}\Big|\le z_{1-\alpha/2}\Big)
\end{aligned}
$$
From Theorem~\ref{t:main}, $n^{1/2}(\hat\theta-\theta_0)\dto N(0,\tau^2)$, and from the
first part, $\hat\tau\pto\tau>0$. Hence, by Slutsky's theorem, we have:
$$
\frac{n^{1/2}(\hat\theta-\theta_0)}{\hat\tau}\dto N(0,1)
$$
which implies that:
$$
\Pr(\theta_0\in I_n)\nto\Phi(z_{1-\alpha/2})-\Phi(-z_{1-\alpha/2})=1-\alpha
$$
where $\Phi$ is the standard normal distribution function. This completes the proof of
the theorem.
\end{proof}

\subsection{Proof of Proposition \ref{p:second}}

\begin{proof}
Throughout this proof, we use the notations $u_{k,n}$, $\Lambda_n$, $T_n$, $S_a$ and
$\bar\xi^{(a)}_n$ from the proof of Lemma~\ref{l:lin}.

\medskip\noindent\emph{Step 1 (a fifth-order expansion of $\K'$).}
Since $\K$ is even, $\K'$ is odd, which means:
$$
\K'(0)=\K'''(0)=\K^{(5)}(0)=0
$$
Let $\epsilon_1>0$ be such that $\K$ is six times continuously differentiable on
$[-\epsilon_1,\epsilon_1]$, and define
$C_5\coloneqq\sup_{|t|\le\epsilon_1}|\K^{(6)}(t)|/120$. Then for $|u|\le\epsilon_1$, a
Taylor expansion of $\K'$ around zero gives, for some $\tilde u$ between $0$ and $u$:
$$
\K'(u)=\underbrace{\K'(0)}_{=0}+\K''(0)u+\underbrace{\frac{\K'''(0)}{2}u^2}_{=0}
+\frac{\K''''(0)}{6}u^3+\underbrace{\frac{\K^{(5)}(0)}{24}u^4}_{=0}
+\underbrace{\frac{\K^{(6)}(\tilde u)}{120}u^5}_{\coloneqq R_5(u)}
$$
Thus, we have:
\begin{equation}\label{eq:taylor5}
\K'(u)=\K''(0)u+\tfrac16\K''''(0)u^3+R_5(u),\qquad |R_5(u)|\le C_5|u|^5,
\qquad |u|\le\epsilon_1
\end{equation}
Now, by Lemma~\ref{l:lin}, $Z_n=O_p(1)$. Thus, we have:
\begin{equation}\label{eq:umax}
\max_{k\in\V}|u_{k,n}|=\frac{1}{b_n}\max_{k\in\V}|Z_n-\xi_{k,n}|=O_p(b_n^{-1})
\end{equation}
and hence \eqref{eq:taylor5} applies at every $u_{k,n}$, $k\in\V$, with probability
tending to one.

\medskip\noindent\emph{Step 2 (the rate).}
Substituting \eqref{eq:taylor5} into the left-hand side of \eqref{eq:foc} with
$u_{k,n}=(Z_n-\xi_{k,n})/b_n$, we have:
$$
\begin{aligned}
& \sum_{k\in\V}\hat{a}_k^*\K'(u_{k,n})\\
={} & \K''(0)\sum_{k\in\V}\hat{a}_k^*u_{k,n}+\frac{\K''''(0)}{6}\sum_{k\in\V}\hat{a}_k^*u_{k,n}^3
+\sum_{k\in\V}\hat{a}_k^*R_5(u_{k,n})\\
={} & \frac{\K''(0)}{b_n}\sum_{k\in\V}\hat{a}_k^*(Z_n-\xi_{k,n})
+\frac{\K''''(0)}{6b_n^3}\sum_{k\in\V}\hat{a}_k^*(Z_n-\xi_{k,n})^3+\sum_{k\in\V}\hat{a}_k^*R_5(u_{k,n})\\
={} & \frac{\K''(0)S_a}{b_n}\big(Z_n-\bar\xi^{(a)}_n\big)
+\frac{\K''''(0)}{6b_n^3}\sum_{k\in\V}\hat{a}_k^*(Z_n-\xi_{k,n})^3+\sum_{k\in\V}\hat{a}_k^*R_5(u_{k,n})
\end{aligned}
$$
where the last step uses $\sum_{k\in\V}\hat{a}_k^*=S_a$ and
$\sum_{k\in\V}\hat{a}_k^*\xi_{k,n}=S_a\bar\xi^{(a)}_n$. By \eqref{eq:foc}, the left-hand side
equals $-\Lambda_n$. Thus, multiplying by $b_n/\{\K''(0)S_a\}$ and recalling that
$\gamma_\K=\K''''(0)/\{6\K''(0)\}$, we have:
\begin{equation}\label{eq:secondorder}
Z_n-\bar\xi^{(a)}_n
=-\frac{\gamma_\K}{b_n^{2}}\cdot\frac{\sum_{k\in\V}\hat{a}_k^*(Z_n-\xi_{k,n})^3}{S_a}
+\underbrace{\Big(-\frac{b_n\Lambda_n}{\K''(0)S_a}\Big)}_{\coloneqq E_n}
+\underbrace{\Big(-\frac{b_n\sum_{k\in\V}\hat{a}_k^*R_5(u_{k,n})}{\K''(0)S_a}\Big)}_{\coloneqq\mathcal R_n}
\end{equation}
Next, we bound each of the three terms on the right-hand side of
\eqref{eq:secondorder}. First, for the remainder $\mathcal R_n$, using
\eqref{eq:taylor5} and \eqref{eq:umax}, we have:
$$
\begin{aligned}
|\mathcal R_n| \le{} & \frac{b_n\sum_{k\in\V}\hat{a}_k^*\,C_5|u_{k,n}|^5}{|\K''(0)|S_a}\\
\le{} & \frac{C_5}{|\K''(0)|}\,b_n\max_{k\in\V}|u_{k,n}|^5
\quad \text{(the factor $S_a$ cancels)}\\
={} & O_p\big(b_n\cdot b_n^{-5}\big)=O_p(b_n^{-4})
\end{aligned}
$$
Second, as $Z_n=O_p(1)$ and $\xi_{k,n}=O_p(1)$, the weighted average
$S_a^{-1}\sum_{k\in\V}\hat{a}_k^*(Z_n-\xi_{k,n})^3$ is $O_p(1)$, which means the first term on
the right-hand side of \eqref{eq:secondorder} is $O_p(b_n^{-2})$. Third, for the leakage
term $E_n$, on the event $\{S_a\ge A_\V/2\}$ we have:
\begin{equation}\label{eq:En-bound}
|E_n|=\frac{b_n|\Lambda_n|}{|\K''(0)|S_a}\le\frac{2\,b_n|\Lambda_n|}{|\K''(0)|A_\V}
\end{equation}
which is $o_p(1)$ by \eqref{eq:leak}. Also, recall from \textit{Step 1} of the proof of
Lemma~\ref{l:lin} that $|\Lambda_n|\le(\sum_{k\notin\V}\hat{a}_k^*)\bar\K\{\Delta/(2h_n)\}$, and
notice that $\sum_{k\notin\V}\hat{a}_k^*\pto\sum_{k\notin\V}a^*_k=\mm(\R\setminus\{0\})$, which
means $\sum_{k\notin\V}\hat{a}_k^*\le2\mm(\R\setminus\{0\})$ with probability tending to one.
Thus, from \eqref{eq:En-bound}, we have:
$$
|E_n|\le\frac{2\,b_n}{|\K''(0)|A_\V}\cdot2\,\mm(\R\setminus\{0\})\,
\bar\K\Big(\frac{\Delta}{2h_n}\Big)
=C\,\mm(\R\setminus\{0\})\,b_n\,\bar\K\Big(\frac{\Delta}{2h_n}\Big),
\qquad C\coloneqq\frac{4}{|\K''(0)|A_\V}
$$
which is the bound stated in the proposition. As seen in \textit{Step 1} of the proof of
Lemma~\ref{l:lin}, $b_n\bar\K\{\Delta/(2h_n)\}=o(n^{-q})$ for every $q>0$, and
$b_n^{-2}=n^{-1}h_n^{-2}\ge n^{-1}$ for large $n$, which means $E_n=o_p(b_n^{-2})$.
Hence, combining the three bounds in \eqref{eq:secondorder}, we have:
\begin{equation}\label{eq:rate2}
Z_n-\bar\xi^{(a)}_n=O_p(b_n^{-2})
\end{equation}

\medskip\noindent\emph{Step 3 (the leading term).}
Fix $k\in\V$, and let us denote $A\coloneqq Z_n-\xi_{k,n}$ and
$B\coloneqq\bar\xi^{(a)}_n-\xi_{k,n}$. Then:
$$
A^3-B^3=(A-B)(A^2+AB+B^2)
$$
where $A-B=Z_n-\bar\xi^{(a)}_n=O_p(b_n^{-2})$ by \eqref{eq:rate2}, which does not depend
on $k$, and $A^2+AB+B^2=O_p(1)$. Thus, averaging over $k\in\V$ with the weights
$\hat{a}_k^*/S_a$, we have:
$$
\begin{aligned}
\frac{\sum_{k\in\V}\hat{a}_k^*(Z_n-\xi_{k,n})^3}{S_a}
={} & \frac{\sum_{k\in\V}\hat{a}_k^*(\bar\xi^{(a)}_n-\xi_{k,n})^3}{S_a}+O_p(b_n^{-2})\\
={} & -\underbrace{\frac{1}{S_a}\sum_{k\in\V}\hat{a}_k^*(\xi_{k,n}-\bar\xi^{(a)}_n)^3}_{\coloneqq\hat\mu^{(a)}_{3,n}}
+O_p(b_n^{-2})
\end{aligned}
$$
Substituting this into \eqref{eq:secondorder} and using $\mathcal R_n=O_p(b_n^{-4})$
from \textit{Step 2}, we have:
$$
\begin{aligned}
Z_n-\bar\xi^{(a)}_n ={} &
-\frac{\gamma_\K}{b_n^2}\Big\{-\hat\mu^{(a)}_{3,n}+O_p(b_n^{-2})\Big\}+E_n+\mathcal R_n\\
={} & \gamma_\K\,\frac{\hat\mu^{(a)}_{3,n}}{b_n^2}+O_p(b_n^{-4})+E_n+O_p(b_n^{-4})
\end{aligned}
$$
which means that:
\begin{equation}\label{eq:secondA}
Z_n-\bar\xi^{(a)}_n=\gamma_\K\,\frac{\hat\mu^{(a)}_{3,n}}{b_n^{2}}+E_n+O_p(b_n^{-4})
\end{equation}

\medskip\noindent\emph{Step 4 (from $\hat a^*$ to $a^*$).}
Let us define $\alpha_S\coloneqq\sum_{k\in\V}\alpha_{k,n}$ and
$\Xi_n\coloneqq\sum_{k\in\V}\alpha_{k,n}\xi_{k,n}$, both of which are $O_p(1)$. Since
$\hat{a}_k^*=a^*_k+n^{-1/2}\alpha_{k,n}$, we have:
$$
\begin{aligned}
S_a ={} & \sum_{k\in\V}a^*_k+n^{-1/2}\sum_{k\in\V}\alpha_{k,n}=A_\V+n^{-1/2}\alpha_S\\
\sum_{k\in\V}\hat{a}_k^*\xi_{k,n} ={} & \sum_{k\in\V}a^*_k\xi_{k,n}
+n^{-1/2}\sum_{k\in\V}\alpha_{k,n}\xi_{k,n}=A_\V\bar\xi_n+n^{-1/2}\Xi_n
\end{aligned}
$$
Thus, expanding $\{1+n^{-1/2}\alpha_S/A_\V\}^{-1}$ to first order, we have:
$$
\begin{aligned}
\bar\xi^{(a)}_n ={} & \frac{A_\V\bar\xi_n+n^{-1/2}\Xi_n}{A_\V+n^{-1/2}\alpha_S}\\
={} & \Big(\bar\xi_n+\frac{\Xi_n}{n^{1/2}A_\V}\Big)
\Big(1+\frac{\alpha_S}{n^{1/2}A_\V}\Big)^{-1}\\
={} & \Big(\bar\xi_n+\frac{\Xi_n}{n^{1/2}A_\V}\Big)
\Big(1-\frac{\alpha_S}{n^{1/2}A_\V}+O_p(n^{-1})\Big)\\
={} & \bar\xi_n+\frac{\Xi_n-\alpha_S\bar\xi_n}{n^{1/2}A_\V}+O_p(n^{-1})
\end{aligned}
$$
Now, observe that $\Xi_n-\alpha_S\bar\xi_n=\sum_{k\in\V}\alpha_{k,n}(\xi_{k,n}-\bar\xi_n)$.
Hence, we have:
\begin{equation}\label{eq:wnoise}
\bar\xi^{(a)}_n-\bar\xi_n
=\frac{1}{n^{1/2}A_\V}\sum_{k\in\V}\alpha_{k,n}(\xi_{k,n}-\bar\xi_n)+O_p(n^{-1})
\end{equation}
Likewise, we have $\hat\mu^{(a)}_{3,n}-\hat\mu_{3,n}=O_p(n^{-1/2})$. In order to see
that, notice that the two quantities differ only through the weights, where
$\hat{a}_k^*/S_a-w^*_k=O_p(n^{-1/2})$, and through the centerings, where
$\bar\xi^{(a)}_n-\bar\xi_n=O_p(n^{-1/2})$ by \eqref{eq:wnoise}, and both enter a
polynomial of the $O_p(1)$ variables $\xi_{k,n}$. Multiplied by $\gamma_\K b_n^{-2}$,
this difference contributes $O_p(n^{-1/2}b_n^{-2})$, and:
$$
n^{-1/2}b_n^{-2}=\big(b_n^{-4}\,n^{-1}\big)^{1/2}\le\max\big(b_n^{-4},n^{-1}\big)
$$
Thus, combining \eqref{eq:secondA} and \eqref{eq:wnoise}, we have:
$$
\begin{aligned}
Z_n-\bar\xi_n ={} & \big(Z_n-\bar\xi^{(a)}_n\big)+\big(\bar\xi^{(a)}_n-\bar\xi_n\big)\\
={} & \gamma_\K\,\frac{\hat\mu^{(a)}_{3,n}}{b_n^{2}}+E_n+O_p(b_n^{-4})
+\frac{1}{n^{1/2}A_\V}\sum_{k\in\V}\alpha_{k,n}(\xi_{k,n}-\bar\xi_n)+O_p(n^{-1})\\
={} & \gamma_\K\,\frac{\hat\mu_{3,n}}{b_n^{2}}
+\frac{1}{n^{1/2}A_\V}\sum_{k\in\V}\alpha_{k,n}(\xi_{k,n}-\bar\xi_n)
+E_n+O_p\big(b_n^{-4}+n^{-1}\big)
\end{aligned}
$$
This completes the proof of Proposition~\ref{p:second}.
\end{proof}

\section{Asymptotic linearity, and proofs of Propositions \ref{p:iv} and \ref{p:mr}}\label{app:setup}

\begin{lemma}[Asymptotic linearity implies Condition~\ref{c:clt}]\label{l:jointclt}
Suppose $\bm W_1,\dots,\bm W_n$ are independent and identically distributed and \eqref{eq:al}
holds for each $k=1,\dots,K$, with $K$ fixed, for functions $\psi_k$ with $\E\{\psi_k(\bm W)\}=0$ and $\E\{\psi_k(\bm W)^2\}<\infty$. Then
Condition~\ref{c:clt} holds with $\bSig_{kl}=\E\{\psi_k(\bm W)\psi_l(\bm W)\}$, where $\bm W$ is a generic copy of $\bm W_i$.
\end{lemma}

\begin{proof}
Let us define $\bm\psi(\bm W)\coloneqq(\psi_1(\bm W),\dots,\psi_K(\bm W))^\top$. By assumption,
$\bm\psi(\bm W)$ is a mean-zero random vector with finite second moments. Also, by the Cauchy-Schwarz inequality, for
every $1\le k,l\le K$ we have:
$$
|\bSig_{kl}|=\big|\E\{\psi_k(\bm W)\psi_l(\bm W)\}\big|
\le\big\{\E\psi_k(\bm W)^2\,\E\psi_l(\bm W)^2\big\}^{1/2}<\infty
$$
Thus $\bSig$ is a well-defined covariance matrix, and it is the covariance matrix of
$\bm\psi(\bm W)$. Hence, as $\bm W_1,\dots,\bm W_n$ are independent and identically distributed, by
the multivariate Lindeberg--L\'evy Central Limit Theorem (CLT), we have:
\begin{equation}\label{eq:psi-clt}
\frac{1}{n^{1/2}}\sum_{i=1}^n\bm\psi(\bm W_i)\dto N(0,\bSig)
\end{equation}
Now, let us define the remainder vector:
$$
\bm r_n\coloneqq\bm\xi_n-\frac{1}{n^{1/2}}\sum_{i=1}^n\bm\psi(\bm W_i)
$$
By \eqref{eq:al}, each coordinate of $\bm r_n$ is $o_p(1)$, and as $K$ is fixed, we can
say that $\|\bm r_n\|=o_p(1)$. Thus, using Slutsky's theorem on \eqref{eq:psi-clt}, we
have:
$$
\bm\xi_n=\frac{1}{n^{1/2}}\sum_{i=1}^n\bm\psi(\bm W_i)+\bm r_n\dto N(0,\bSig)
$$
which is Condition~\ref{c:clt} with $\bSig_{kl}=\E\{\psi_k(\bm W)\psi_l(\bm W)\}$. This completes
the proof of Lemma~\ref{l:jointclt}.
\end{proof}

\begin{proof}[Proof of Proposition~\ref{p:iv}]
Recall the notations that we will be using for the proof. Throughout,
$\theta_k\coloneqq\Gamma_k/\gamma_k=\theta_0+b_k$ and $\nu_i=\epsilon_i+\theta_0\delta_i$,
which means:
$$
\nu_i-\theta_k\delta_i=\epsilon_i+\theta_0\delta_i-(\theta_0+b_k)\delta_i
=\epsilon_i-b_k\delta_i
$$
Also, as $\bZ_i$, $\epsilon_i$ and $\delta_i$ have finite fourth moments, the
Cauchy-Schwarz inequality ensures that $\bZ_i\nu_i$, $\bZ_i\delta_i$, $\bZ_i\epsilon_i$
and $\|\bZ_i\|^2$ have finite second moments, and that every product of the form
$\|\bZ_i\|^2\,v_iv_i'$ with $v_i,v_i'\in\{|\epsilon_i|,|\delta_i|,\|\bZ_i\|\}$ has a
finite first moment. We prove the three claims of the proposition in three steps.

\medskip\noindent\emph{Step 1 (asymptotic linearity).}
Notice that $\E(\bZ_i\nu_i)=\theta_0\E(\bZ_i\delta_i)+\E(\bZ_i\epsilon_i)=0$. Thus, by the
Weak Law of Large Numbers (WLLN) we have $\hat Q\pto Q$, and by CLT we have
$n^{-1/2}\sum_i\bZ_i\nu_i=O_p(1)$. Recall that $\hat\bGam$ is the least squares
coefficient of $Y$ on $\bZ$ and that $Y_i=\bZ_i^\top\bGam+\nu_i$. Hence, we have:
$$
\begin{aligned}
n^{1/2}(\hat\bGam-\bGam) ={} & \hat Q^{-1}\,\frac{1}{n^{1/2}}\sum_{i=1}^n\bZ_i\nu_i\\
={} & Q^{-1}\,\frac{1}{n^{1/2}}\sum_{i=1}^n\bZ_i\nu_i
+\underbrace{\big(\hat Q^{-1}-Q^{-1}\big)}_{o_p(1)}
\underbrace{\frac{1}{n^{1/2}}\sum_{i=1}^n\bZ_i\nu_i}_{O_p(1)}\\
={} & Q^{-1}\,\frac{1}{n^{1/2}}\sum_{i=1}^n\bZ_i\nu_i+o_p(1)
\end{aligned}
$$
Similarly, we have
$n^{1/2}(\hat\bgam-\bgam)=Q^{-1}n^{-1/2}\sum_i\bZ_i\delta_i+o_p(1)$. Now, as
$\Gamma_k=\theta_k\gamma_k$, observe that:
$$
\hat\theta_k-\theta_k=\frac{\hat\Gamma_k-\theta_k\hat\gamma_k}{\hat\gamma_k}
=\frac{(\hat\Gamma_k-\Gamma_k)-\theta_k(\hat\gamma_k-\gamma_k)}{\hat\gamma_k}
$$
Thus, as $\hat\gamma_k\pto\gamma_k\ne0$, we have:
$$
\begin{aligned}
n^{1/2}(\hat\theta_k-\theta_k) ={} &
\frac{n^{1/2}(\hat\Gamma_k-\Gamma_k)-\theta_k\,n^{1/2}(\hat\gamma_k-\gamma_k)}{\hat\gamma_k}\\
={} & \frac{1}{\gamma_k}\Big\{e_k^\top Q^{-1}\frac{1}{n^{1/2}}\sum_{i=1}^n\bZ_i\nu_i
-\theta_k\,e_k^\top Q^{-1}\frac{1}{n^{1/2}}\sum_{i=1}^n\bZ_i\delta_i\Big\}+o_p(1)\\
={} & \frac{1}{n^{1/2}}\sum_{i=1}^n
\underbrace{\frac{e_k^\top Q^{-1}\bZ_i(\nu_i-\theta_k\delta_i)}{\gamma_k}}_{=\psi_k(\bm W_i)}
+o_p(1)
\end{aligned}
$$
As $\theta_k=\theta_0+\pi_k/\gamma_k$ and $\nu_i-\theta_k\delta_i=\epsilon_i-b_k\delta_i$,
this is \eqref{eq:al} with $b_k=\pi_k/\gamma_k$ and the $\psi_k$ defined after \eqref{eq:al}. Also, $\psi_k$
has mean zero because $\E(\bZ_i\epsilon_i)=\E(\bZ_i\delta_i)=0$, and it has a finite
second moment by the moment bounds above. Thus Condition~\ref{c:clt} follows from
Lemma~\ref{l:jointclt}, with $\bSig_{kl}=\E\{\psi_k(\bm W)\psi_l(\bm W)\}$.

\medskip\noindent\emph{Step 2 (positive definiteness).}
For $k\in\V$ we have $b_k=0$, which means:
$$
\psi_k(\bm W_i)=\frac{e_k^\top Q^{-1}\bZ_i\,\epsilon_i}{\gamma_k}
$$
Fix any nonzero $\bm c\in\R^{|\V|}$ and define:
$$
\bm v\coloneqq Q^{-1}\sum_{k\in\V}\frac{c_k}{\gamma_k}\,e_k
$$
which is nonzero because $Q^{-1}$ is nonsingular. Then, as $Q^{-1}$ is symmetric, we
have:
$$
\sum_{k\in\V}c_k\psi_k(\bm W_i)
=\Big(\sum_{k\in\V}\frac{c_k}{\gamma_k}\,e_k\Big)^\top Q^{-1}\bZ_i\,\epsilon_i
=\bm v^\top\bZ_i\,\epsilon_i
$$
Thus, we have:
$$
\begin{aligned}
\bm c^\top\bSig_{\V\V}\bm c ={} & \E\Big\{\Big(\sum_{k\in\V}c_k\psi_k(\bm W_i)\Big)^2\Big\}\\
={} & \E\big\{(\bm v^\top\bZ_i)^2\epsilon_i^2\big\}\\
={} & \E\big\{(\bm v^\top\bZ_i)^2\,\E(\epsilon_i^2\mid\bZ_i)\big\}
\end{aligned}
$$
Now, since $\E\{(\bm v^\top\bZ_i)^2\}=\bm v^\top Q\bm v>0$, the event
$\{\bm v^\top\bZ_i\ne0\}$ has positive probability, and on this event
$\E(\epsilon_i^2\mid\bZ_i)>0$ almost surely by the assumption of the proposition.
Therefore the expectation above is strictly positive, i.e.
$\bm c^\top\bSig_{\V\V}\bm c>0$. As $\bm c$ was arbitrary, this shows that $\bSig_{\V\V}$
is positive definite. Finally, $w^*_k>0$ for $k\in\V$ and $w^*_k=0$ for $k\notin\V$, which means $\tau^2=\bm w^{*\top}_\V\bSig_{\V\V}\bm w^*_\V$ with $\bm w^*_\V\ne\bm0$, and hence $\tau^2>0$.

\medskip\noindent\emph{Step 3 (consistency of $\widehat\bSig$).}
Let us define $\hat g_k\coloneqq\hat Q^{-1}e_k/\hat\gamma_k$ and
$g_k\coloneqq Q^{-1}e_k/\gamma_k$, so that:
$$
\hat\psi_k(\bm W_i)=\hat g_k^\top\bZ_i\,(\hat\nu_i-\hat\theta_k\hat\delta_i),\qquad
\psi_k(\bm W_i)=g_k^\top\bZ_i\,(\nu_i-\theta_k\delta_i)
$$
and $\|\hat g_k-g_k\|=o_p(1)$, as $\hat Q\pto Q$ and $\hat\gamma_k\pto\gamma_k\ne0$. Recall
that $\hat\nu_i=\nu_i-\bZ_i^\top(\hat\bGam-\bGam)$ and
$\hat\delta_i=\delta_i-\bZ_i^\top(\hat\bgam-\bgam)$. Thus, we have:
$$
\begin{aligned}
\hat\nu_i-\hat\theta_k\hat\delta_i ={} & \nu_i-\bZ_i^\top(\hat\bGam-\bGam)
-\hat\theta_k\delta_i+\hat\theta_k\bZ_i^\top(\hat\bgam-\bgam)\\
={} & (\nu_i-\theta_k\delta_i)-(\hat\theta_k-\theta_k)\delta_i
-\bZ_i^\top(\hat\bGam-\bGam)+\hat\theta_k\bZ_i^\top(\hat\bgam-\bgam)
\end{aligned}
$$
Using this and $|\nu_i-\theta_k\delta_i|\le|\epsilon_i|+|b_k||\delta_i|$, we have:
$$
\begin{aligned}
& |\hat\psi_k(\bm W_i)-\psi_k(\bm W_i)|\\
={} & \big|(\hat g_k-g_k)^\top\bZ_i(\nu_i-\theta_k\delta_i)
+\hat g_k^\top\bZ_i\big\{(\hat\nu_i-\hat\theta_k\hat\delta_i)-(\nu_i-\theta_k\delta_i)\big\}\big|\\
\le{} & \|\hat g_k-g_k\|\,\|\bZ_i\|\,(|\epsilon_i|+|b_k||\delta_i|)\\
& +\|\hat g_k\|\,\|\bZ_i\|\,\big\{|\hat\theta_k-\theta_k|\,|\delta_i|
+\|\bZ_i\|\,\|\hat\bGam-\bGam\|+|\hat\theta_k|\,\|\bZ_i\|\,\|\hat\bgam-\bgam\|\big\}\\
\le{} & \omega_n\,\underbrace{\|\bZ_i\|\,(|\epsilon_i|+|\delta_i|+\|\bZ_i\|)}_{\coloneqq m_i}
\end{aligned}
$$
where:
$$
\omega_n\coloneqq\max_{k\le K}\Big[\|\hat g_k-g_k\|\,(1+|b_k|)
+\|\hat g_k\|\,\big\{|\hat\theta_k-\theta_k|+\|\hat\bGam-\bGam\|
+|\hat\theta_k|\,\|\hat\bgam-\bgam\|\big\}\Big]
$$
Notice that $\omega_n$ does not depend on $i$. Also, $\omega_n=o_p(1)$, as it is a polynomial
in $\|\hat g_k-g_k\|$, $\|\hat g_k\|$, $|\hat\theta_k-\theta_k|$, $\|\hat\bGam-\bGam\|$,
$\|\hat\bgam-\bgam\|$ and $|\hat\theta_k|$ in which every term contains at least one
$o_p(1)$ factor. Similarly, defining $C\coloneqq\max_{k\le K}\|g_k\|\,(1+|b_k|)$, we have:
$$
|\psi_k(\bm W_i)|\le\|g_k\|\,\|\bZ_i\|\,(|\epsilon_i|+|b_k||\delta_i|)
\le C\,\|\bZ_i\|\,(|\epsilon_i|+|\delta_i|)\le C\,m_i
$$
Therefore, for every $1\le k,l\le K$, we have:
$$
\begin{aligned}
& \Big|\frac1n\sum_{i=1}^n\{\hat\psi_k\hat\psi_l-\psi_k\psi_l\}(\bm W_i)\Big|\\
={} & \Big|\frac1n\sum_{i=1}^n\big\{(\hat\psi_k-\psi_k)\psi_l+\psi_k(\hat\psi_l-\psi_l)
+(\hat\psi_k-\psi_k)(\hat\psi_l-\psi_l)\big\}(\bm W_i)\Big|\\
\le{} & (2C\omega_n+\omega_n^2)\,
\underbrace{\frac1n\sum_{i=1}^n\|\bZ_i\|^2(|\epsilon_i|+|\delta_i|+\|\bZ_i\|)^2}_{O_p(1)}
=o_p(1)
\end{aligned}
$$
where the average is $O_p(1)$ by WLLN and the moment bounds above. Finally, as
$\E|\psi_k\psi_l|<\infty$, WLLN gives
$n^{-1}\sum_i\psi_k(\bm W_i)\psi_l(\bm W_i)\pto\bSig_{kl}$. Combining the two statements, we
have:
$$
\widehat\bSig_{kl}=\frac1n\sum_{i=1}^n\hat\psi_k(\bm W_i)\hat\psi_l(\bm W_i)\pto\bSig_{kl}
\quad\text{for every }1\le k,l\le K
$$
i.e. $\widehat\bSig\pto\bSig$. This completes the proof of Proposition~\ref{p:iv}.
\end{proof}

\begin{proof}[Proof of Proposition~\ref{p:mr}]
Recall that $\theta_j=\Gamma_j/\gamma_j=\theta_0+\alpha_j/\gamma_j$, which means
$b_j=\theta_j-\theta_0=\alpha_j/\gamma_j$. As $\Gamma_j=\theta_j\gamma_j$ and
$\hat\gamma_j\pto\gamma_j\ne0$, we have:
$$
\begin{aligned}
\xi_{j,n} ={} & n^{1/2}(\hat\theta_j-\theta_j)\\
={} & \frac{n^{1/2}(\hat\Gamma_j-\Gamma_j)-\theta_j\,n^{1/2}(\hat\gamma_j-\gamma_j)}{\hat\gamma_j}\\
={} & \underbrace{\frac{n^{1/2}(\hat\Gamma_j-\Gamma_j)
-\theta_j\,n^{1/2}(\hat\gamma_j-\gamma_j)}{\gamma_j}}_{\coloneqq\xi^{\circ}_{j,n}}+o_p(1)
\end{aligned}
$$
By the assumption of the proposition, the $2K$ coefficients
$n^{1/2}(\hat\gamma_j-\gamma_j)$ and $n^{1/2}(\hat\Gamma_j-\Gamma_j)$, $1\le j\le K$,
converge jointly to independent Gaussian limits. Thus the vector of the leading terms
$(\xi^{\circ}_{1,n},\dots,\xi^{\circ}_{K,n})^\top$ converges to a Gaussian vector with
independent coordinates, where the $j$-th coordinate has mean zero and variance:
$$
\frac{s^2_{Yj}+\theta_j^2s^2_{Xj}}{\gamma_j^2}=\bSig_{jj}
$$
Hence, by Slutsky's theorem, we have $\bm\xi_n\dto N(0,\bSig)$ with this diagonal
$\bSig$, which is Condition~\ref{c:clt} with $b_j=\alpha_j/\gamma_j$.

Next, each diagonal entry of $\bSig$ is positive because $s_{Yj}>0$. As $\bSig$ is
diagonal, this means $\bSig_{\V\V}$ is positive definite. Hence $\tau^2>0$, as in \textit{Step 2} of the proof of Proposition~\ref{p:iv}.

Finally, for the plug-in estimator, observe that:
$$
\widehat\bSig_{jj}=\frac{n(\hat\sigma^2_{Yj}+\hat\theta_j^2\hat\sigma^2_{Xj})}{\hat\gamma_j^2}
=\frac{(n^{1/2}\hat\sigma_{Yj})^2+\hat\theta_j^2\,(n^{1/2}\hat\sigma_{Xj})^2}{\hat\gamma_j^2}
$$
which is a continuous function of $n^{1/2}\hat\sigma_{Yj}$, $n^{1/2}\hat\sigma_{Xj}$,
$\hat\theta_j$ and $\hat\gamma_j$. Each of these converges in probability to its
population counterpart, i.e. to $s_{Yj}$, $s_{Xj}$, $\theta_j$ and $\gamma_j\ne0$
respectively. Thus, by the continuous mapping theorem, we have
$\widehat\bSig_{jj}\pto\bSig_{jj}$. This completes the proof of Proposition~\ref{p:mr}.
\end{proof}

\section{Kernel-class invariance}\label{app:masterstmt}

\begin{theorem}[Kernel-class invariance]\label{t:master}
Let $\mathscr W$ be the set of kernels satisfying Condition~\ref{c:kern}. Under
Conditions~\ref{c:clt}--\ref{c:band}, and under the assumptions of
Theorem~\ref{t:infer} for its conclusions, the conclusions of Theorem~\ref{t:main},
Proposition~\ref{p:lin} and Theorem~\ref{t:infer} hold for
$\hat\theta_\rho$ defined by \eqref{eq:est} with any $\rho\in\mathscr W$, with the same
$\bm w^*$ and $\tau^2$; consequently
$n^{1/2}(\hat\theta_{\rho_1}-\hat\theta_{\rho_2})=o_p(1)$ for any
$\rho_1,\rho_2\in\mathscr W$ and any two admissible bandwidths. Monotone bounded scores
are excluded: if $\rho'$ is odd, monotone and differentiable at zero, with limits
$\pm g_\infty\neq0$, and $\hat\theta_\rho$ is a root of
$\sum_k\hat{a}_k^*\rho'\{(\theta-\hat\theta_k)/h_n\}=0$, root-$n$
consistency fails unless $\sum_{k\notin\V}a^*_k\,\mathrm{sign}(b_k)=0$.
\end{theorem}

A smoothed median, whose score is monotone,
does not inherit the conclusion: its estimating equation retains a contribution from
every invalid candidate no matter how far away, and that contribution vanishes only if
the invalid biases happen to balance in sign.

Proposition~\ref{p:second} says more than Theorem~\ref{t:master}. Two kernels agree to
first order but part company at second order through the constant $\gamma_\K$:
$$
Z_n^{(\rho_1)}-Z_n^{(\rho_2)}
=\big(\gamma_{\rho_1}-\gamma_{\rho_2}\big)\frac{\hat\mu_{3,n}}{b_n^{2}}
+O_p\!\big(b_n^{-4}+n^{-1}\big),
$$
at a common bandwidth; the third moment is common to both, while the leakage
terms $E_n$ differ with the kernel but are each superpolynomially small and are
absorbed into the remainder. With different bandwidths the leading coefficient becomes
$\gamma_{\rho_1}/b_{n,1}^2-\gamma_{\rho_2}/b_{n,2}^2$. The choice of kernel is
therefore irrelevant for inference but visible in the finite-sample error, and the
difference is proportional to a quantity the data supply.

\subsection*{Proof of Theorem \ref{t:master}}\label{app:master}

\begin{proof}
For the proof of this theorem, we will go back to the proofs in
Section~\ref{app:fixed} and observe that they use the kernel only through the properties
listed in Condition~\ref{c:kern}. Lemma~\ref{l:loc} uses boundedness, strict decrease in
$|t|$, continuity at zero and vanishing tails of $\rho$ in its \textit{Steps 0--2}, and
$C^2$ smoothness, $\rho''(0)<0$ and vanishing tails of $\rho''$ in its \textit{Step 3}.
Lemma~\ref{l:ift} uses $C^2$ smoothness, $\rho''(0)<0$ and vanishing tails. Lemma~\ref{l:lin} uses $\rho'(0)=0$,
differentiability of $\rho'$ at zero and superpolynomial decay of $\rho'$. Thus every
display in those proofs holds with $\K$ replaced by any $\rho\in\mathscr W$.

Now, recall from \eqref{eq:expand} in the proof of Lemma~\ref{l:lin} that the curvature
$\rho''(0)$ multiplies both $Z_n$ and $\bar\xi^{(a)}_n$ and cancels. Hence the linear
representation, the oracle weights, the limit law and the limit of $\hat\tau^2$ do not depend
on $\rho$ or on the bandwidth constant. In particular, denoting
$Z_n^{(\rho)}\coloneqq n^{1/2}(\hat\theta_\rho-\theta_0)$, for any
$\rho_1,\rho_2\in\mathscr W$ and any two admissible bandwidths, Lemma~\ref{l:lin} gives:
$$
Z_n^{(\rho_1)}=\sum_{k\in\V}w^*_k\xi_{k,n}+o_p(1)
\qquad\text{and}\qquad
Z_n^{(\rho_2)}=\sum_{k\in\V}w^*_k\xi_{k,n}+o_p(1)
$$
Thus, subtracting the two representations, we have:
$$
n^{1/2}(\hat\theta_{\rho_1}-\hat\theta_{\rho_2})=Z_n^{(\rho_1)}-Z_n^{(\rho_2)}=o_p(1)
$$
This completes the proof of the first part of the theorem.

Next, we move to the exclusion of monotone scores. Let $g\coloneqq\rho'$ be bounded, odd,
monotone and differentiable at zero, with $g(\pm\infty)=\pm g_\infty\ne0$, and let
$\hat\theta_\rho$ be a root of the estimating equation
$\sum_{k\le K}\hat{a}_k^*\,g\{(\theta-\hat\theta_k)/h_n\}=0$. Consider any
$\theta=\theta_0+O_p(n^{-1/2})$. We split the left-hand side of the estimating equation
into the valid and the invalid contributions:
$$
\sum_{k\le K}\hat{a}_k^*\,g\Big(\frac{\theta-\hat\theta_k}{h_n}\Big)
=\underbrace{\sum_{k\in\V}\hat{a}_k^*\,g\Big(\frac{\theta-\hat\theta_k}{h_n}\Big)}_{O_p(1/b_n)}
+\underbrace{\sum_{k\notin\V}\hat{a}_k^*\,g\Big(\frac{\theta-\hat\theta_k}{h_n}\Big)}_{\pto\,B}
$$
where $B\coloneqq-g_\infty\sum_{k\notin\V}a^*_k\,\mathrm{sign}(b_k)$. Let us see why the
two contributions behave this way. First, for $k\in\V$, we have:
$$
\frac{\theta-\hat\theta_k}{h_n}=\frac{n^{1/2}(\theta-\theta_0)-\xi_{k,n}}{b_n}
=O_p\Big(\frac{1}{b_n}\Big)
$$
Since $g$ is odd, we have $g(0)=0$, and as $g$ is differentiable at zero, $g(u)=O(|u|)$
as $u\to0$. Thus the valid contribution is $O_p(1/b_n)$, which is $o_p(1)$ as
$b_n\to\infty$. Second, for $k\notin\V$, we have $\theta-\hat\theta_k=-b_k+O_p(n^{-1/2})$,
and thus $(\theta-\hat\theta_k)/h_n$ diverges to $-\mathrm{sign}(b_k)\cdot\infty$ as
$h_n\to0$, which means $g\{(\theta-\hat\theta_k)/h_n\}\pto-\mathrm{sign}(b_k)\,g_\infty$.
Combining this with $\hat{a}_k^*\pto a^*_k$ gives the limit $B$ of the invalid contribution.

Now suppose that $\hat\theta_\rho$ is root-$n$ consistent, i.e.
$\hat\theta_\rho=\theta_0+O_p(n^{-1/2})$. Then the display above applies at
$\theta=\hat\theta_\rho$, and thus the left-hand side of the estimating equation at
$\hat\theta_\rho$ converges in probability to $B$. Also, the left-hand side is equal to
zero, as $\hat\theta_\rho$ is a root. Hence $B=0$, and as $g_\infty\ne0$, this means
$\sum_{k\notin\V}a^*_k\,\mathrm{sign}(b_k)=0$. This shows that root-$n$ consistency fails
unless $\sum_{k\notin\V}a^*_k\,\mathrm{sign}(b_k)=0$, and completes the proof of the
theorem.
\end{proof}

\section{Invalidity at the parametric scale}\label{app:boundary}

\begin{proposition}[Invalidity at the parametric scale]\label{p:boundary}
Assume Conditions~\ref{c:kern} and \ref{c:band} and $\widehat\bSig\pto\bSig$, and suppose one
candidate $j$ has $b_{j,n}=cn^{-1/2}$ for a fixed $c\neq0$, with Condition~\ref{c:clt}
holding along this array with $b_j$ replaced by $b_{j,n}$, and with
Condition~\ref{c:margin} and the gap in \eqref{eq:gap} holding for the remaining invalid candidates. Then for every kernel
$\rho\in\mathscr W$ and every bandwidth satisfying Condition~\ref{c:band}, candidate $j$
is pooled with the valid candidates:
$$
n^{1/2}(\hat\theta-\theta_0)\ \dto\ N(\tilde w_jc,\ \tilde\tau^2),\qquad
\tilde w_j=\frac{a^*_j}{A_\V+a^*_j}>0,
$$
with $\tilde\tau^2=\tilde{\bm w}^\top\bSig\tilde{\bm w}$ the variance of the weighted mean over $\V\cup\{j\}$,
which is assumed positive (it is when $\bSig_{\tilde\V\tilde\V}$ is positive
definite; positive definiteness of $\bSig_{\V\V}$ alone does not imply it), and the
coverage of the interval $I_n$ of Section~\ref{ss:deriv} converges to
$$
\Phi\big(z_{1-\alpha/2}-|\tilde w_jc|/\tilde\tau\big)
-\Phi\big(-z_{1-\alpha/2}-|\tilde w_jc|/\tilde\tau\big)\ <\ 1-\alpha,
$$
tending to zero as $|c|\to\infty$. No interval of the form of $I_n$, for any
kernel in $\mathscr W$ and any bandwidth satisfying Condition~\ref{c:band}, is
uniformly valid over invalidity of order $n^{-1/2}$.
\end{proposition}

Shrinking $h_n$ below $n^{-1/2}$ would separate candidate $j$, but would also stop pooling
the valid candidates and destroy the root-$n$ limit.

\subsection*{Proof of Proposition \ref{p:boundary}}

\begin{proof}
Let us define $\tilde\V\coloneqq\V\cup\{j\}$ and
$\tilde\xi_{k,n}\coloneqq\xi_{k,n}+c\,\mathbf 1\{k=j\}$. Then for every $k\in\tilde\V$,
we have:
$$
\hat\theta_k=\theta_0+n^{-1/2}\tilde\xi_{k,n}
$$
and, as Condition~\ref{c:clt} holds along this array, we have
$\tilde{\bm\xi}_n\dto N(ce_j,\bSig)$.

First we show that candidate $j$ enters every step of
Lemmas~\ref{l:loc}--\ref{l:lin} exactly as a valid candidate does. Notice that the kernel
argument of candidate $j$ at any $x=\theta_0+O_p(n^{-1/2})$ is
$(Z_n-\tilde\xi_{j,n})/b_n\pto0$, which is all that those steps use of a valid
candidate. Also, the remaining invalid candidates satisfy Condition~\ref{c:margin}
and \eqref{eq:gap} with the valid mass enlarged from $A_\V$ to $A_\V+a^*_j$, which only
widens the margin. Thus Lemma~\ref{l:loc} gives localization and uniqueness, and
Lemma~\ref{l:lin} gives:
$$
\begin{aligned}
Z_n ={} & \sum_{k\in\tilde\V}\tilde w_k\tilde\xi_{k,n}+o_p(1)\\
={} & \sum_{k\in\tilde\V}\tilde w_k\xi_{k,n}+\tilde w_jc+o_p(1)
\end{aligned}
\qquad\text{where}\quad\tilde w_k\coloneqq\frac{a^*_k}{A_\V+a^*_j}
$$
Hence, as $\bm\xi_n\dto N(0,\bSig)$, we have:
$$
n^{1/2}(\hat\theta-\theta_0)=Z_n\dto N(\tilde w_jc,\tilde\tau^2),
\qquad\tilde\tau^2=\tilde{\bm w}^\top\bSig\tilde{\bm w}
$$
where $\tilde\tau^2>0$ by assumption.

Next, we show the coverage statement. By the argument in the proof of Proposition~\ref{p:weights}, applied with $\tilde\V$ in place of $\V$, the derivative weights
converge to $\tilde{\bm w}$, i.e. $\hat{\bm w}\pto\tilde{\bm w}$, and as
$\widehat\bSig\pto\bSig$, we have
$\hat\tau^2=\hat{\bm w}^\top\widehat\bSig\hat{\bm w}\pto\tilde\tau^2$. Thus, by Slutsky's
theorem, the studentized statistic satisfies:
$$
\frac{n^{1/2}(\hat\theta-\theta_0)}{\hat\tau}\dto N\Big(\frac{\tilde w_jc}{\tilde\tau},1\Big)
$$
Denoting $\mu_c\coloneqq\tilde w_jc/\tilde\tau$, we have:
$$
\begin{aligned}
\Pr(\theta_0\in I_n) ={} &
\Pr\Big(\Big|\frac{n^{1/2}(\hat\theta-\theta_0)}{\hat\tau}\Big|\le z_{1-\alpha/2}\Big)\\
\nto{} & \Phi\big(z_{1-\alpha/2}-\mu_c\big)-\Phi\big(-z_{1-\alpha/2}-\mu_c\big)\\
={} & \Phi\big(z_{1-\alpha/2}-|\mu_c|\big)-\Phi\big(-z_{1-\alpha/2}-|\mu_c|\big)
\end{aligned}
$$
where the last step uses the symmetry of the standard normal distribution. This is the
displayed Gaussian-shift formula, which is below $1-\alpha$ for $c\ne0$ and tends to zero
as $|c|\to\infty$.

Finally, observe that the argument above holds for every $\rho\in\mathscr W$ and every
bandwidth satisfying Condition~\ref{c:band}. Hence no interval of the form of $I_n$ is
uniformly valid over invalidity of order $n^{-1/2}$. This completes the proof of
Proposition~\ref{p:boundary}.
\end{proof}

\section{Why root-\texorpdfstring{$n$}{n}: comparison with classical mode estimation}
\label{s:rates}

This section expands Remark~\ref{r:rates} of the main text. The classical kernel mode and the smoothed mode both maximize a sum of smoothing functions centered at data points, yet one
converges at rate $n^{-2/7}$ and the other at rate $n^{-1/2}$. We write $\kk$ for the classical density-estimation kernel and keep $\K$ for the kernel of the smoothed mode.

In the classical problem $X_1,\dots,X_n$ are independent draws from a fixed density
$f$ with a smooth peak at $m$, so $f'(m)=0$, $f''(m)<0$ and $f\in C^3$ near $m$, and
$\hat m$ maximizes $\hat f_n(x)=(nh)^{-1}\sum_{i=1}^n\kk\{(x-X_i)/h\}$. A one-step
Newton argument gives $\hat m-m\approx-\hat f_n'(m)/\hat f_n''(m)$. The score
$\hat f_n'(m)$ has a smoothing bias of order $h^2$ and a standard deviation of order
$(nh^3)^{-1/2}$ \citep[eq.~(2.2)]{romano1988}, and the curvature $\hat f_n''(m)$ tends to the
constant $f''(m)$. Balancing the two terms gives $h\asymp n^{-1/7}$ and the rate
$n^{-2/7}$ \citep{eddy1980,romano1988}, and this rate is locally minimax
\citep{romano1988}.

For the smoothed mode, the same three quantities behave differently.

\begin{proposition}[Rate of the smoothed mode]\label{p:voting}
Under Conditions~\ref{c:clt}--\ref{c:band},
$$
L_n'(\theta_0)=-\frac{\K''(0)}{n^{1/2}h_n^{2}}\sum_{k\in\V}a^*_k\xi_{k,n}
+o_p\Big(\frac{1}{n^{1/2}h_n^{2}}\Big)
+O_p\Big\{\frac{\bar\K(\Delta/2h_n)}{h_n}\Big\}
$$
and
$$
L_n''(\hat\theta)=\frac{\K''(0)A_\V}{h_n^{2}}\{1+o_p(1)\}:
$$
the valid candidates contribute a fluctuation of order $n^{-1/2}h_n^{-2}$ with no
systematic part at first order, the invalid candidates contribute a leakage of order
$h_n^{-1}\bar\K(\Delta/2h_n)$, and the curvature is of order $h_n^{-2}$. The Newton
quotient is therefore
$$
\hat\theta-\theta_0
=O_p\Big(\frac{n^{-1/2}h_n^{-2}}{h_n^{-2}}\Big)
+O_p\Big\{\frac{h_n^{-1}\bar\K(\Delta/2h_n)}{h_n^{-2}}\Big\}
=O_p(n^{-1/2})+O_p\{h_n\,\bar\K(\Delta/2h_n)\}
=O_p(n^{-1/2}) :
$$
the bandwidth cancels exactly between fluctuation and curvature, and the smoothing
bias of the classical problem is replaced by a superpolynomially small leakage term.
Hence root-$n$, for every admissible bandwidth.
\end{proposition}

\begin{proof}
Differentiating $L_n$ in \eqref{eq:est}, we have:
$$
L_n'(x)=\frac{1}{h_n}\sum_{k\le K}\hat{a}_k^*\K'\{u_k(x)\},\qquad
L_n''(x)=\frac{1}{h_n^2}\sum_{k\le K}\hat{a}_k^*\K''\{u_k(x)\}
$$
First we look at $L_n'(\theta_0)$, where we consider the valid and the invalid
candidates separately. For $k\in\V$, recall that $u_k(\theta_0)=-\xi_{k,n}/b_n$. Thus,
using the expansion $\K'(u)=\{\K''(0)+\varrho(u)\}u$ from \textit{Step 2} of the proof
of Lemma~\ref{l:lin} and $h_nb_n=n^{1/2}h_n^2$, we have:
$$
\begin{aligned}
\frac{1}{h_n}\sum_{k\in\V}\hat{a}_k^*\K'\{u_k(\theta_0)\}
={} & -\frac{1}{h_nb_n}\sum_{k\in\V}\hat{a}_k^*\big[\K''(0)+\varrho\{u_k(\theta_0)\}\big]\xi_{k,n}\\
={} & -\frac{\K''(0)}{n^{1/2}h_n^2}\sum_{k\in\V}\hat{a}_k^*\xi_{k,n}
-\frac{1}{n^{1/2}h_n^2}\sum_{k\in\V}\hat{a}_k^*\,\varrho\{u_k(\theta_0)\}\,\xi_{k,n}\\
={} & -\frac{\K''(0)}{n^{1/2}h_n^2}\sum_{k\in\V}a^*_k\xi_{k,n}
+o_p\Big(\frac{1}{n^{1/2}h_n^2}\Big)
\end{aligned}
$$
where the last step uses $\hat{a}_k^*\pto a^*_k$, $\xi_{k,n}=O_p(1)$ and
$\varrho\{u_k(\theta_0)\}\pto0$, as $u_k(\theta_0)\pto0$ and $\varrho$ is continuous at
$0$ with $\varrho(0)=0$. Now, for $k\notin\V$, we have
$|u_k(\theta_0)|\ge\Delta/(2h_n)$ with probability tending to one, as seen in
\textit{Step 0} of the proof of Lemma~\ref{l:loc}. Thus, as in \textit{Step 1} of the
proof of Lemma~\ref{l:lin}, we have:
$$
\Big|\frac{1}{h_n}\sum_{k\notin\V}\hat{a}_k^*\K'\{u_k(\theta_0)\}\Big|
\le\frac{1}{h_n}\underbrace{\Big(\sum_{k\notin\V}\hat{a}_k^*\Big)}_{O_p(1)}
\bar\K\Big(\frac{\Delta}{2h_n}\Big)
=O_p\Big\{\frac{\bar\K(\Delta/2h_n)}{h_n}\Big\}
$$
Combining the two parts gives the stated display for $L_n'(\theta_0)$.

Next, for the curvature, from \eqref{eq:curvA} in Lemma~\ref{l:ift}, we have:
$$
L_n''(\hat\theta)=\frac{1}{h_n^2}\sum_{k\le K}\hat{a}_k^*\K''\{u_k(\hat\theta)\}
=\frac{1}{h_n^2}\big\{\K''(0)A_\V+o_p(1)\big\}
=\frac{\K''(0)A_\V}{h_n^2}\{1+o_p(1)\}
$$
Now we make the Newton quotient in the statement exact. Since $\hat\theta$ maximizes
$L_n$, we have $L_n'(\hat\theta)=0$. Thus, by the mean value theorem, there exists a
$\tilde\theta$ between $\theta_0$ and $\hat\theta$ such that:
$$
0=L_n'(\hat\theta)=L_n'(\theta_0)+L_n''(\tilde\theta)\,(\hat\theta-\theta_0)
$$
Also, observe that $|\tilde\theta-\theta_0|\le|\hat\theta-\theta_0|=o_p(h_n)$ from Lemma~\ref{l:loc}. Hence the argument for \eqref{eq:curvA} in part (b) of the proof of Lemma~\ref{l:ift} applies at $\tilde\theta$ in place of $\hat\theta$, and we have:
$$
L_n''(\tilde\theta)=\frac{\K''(0)A_\V}{h_n^2}\{1+o_p(1)\}
$$
which is nonzero with probability tending to one. This implies that:
$$
\hat\theta-\theta_0=-\frac{L_n'(\theta_0)}{L_n''(\tilde\theta)}
$$
i.e. the quotient in the statement is exact with $L_n''(\tilde\theta)$ in place of $L_n''(\hat\theta)$, and the two curvatures have the same leading term.

Finally, the rate $\hat\theta-\theta_0=O_p(n^{-1/2})$ follows from Lemma~\ref{l:lin}, which gives $Z_n=n^{1/2}(\hat\theta-\theta_0)=O_p(1)$. This completes the proof of Proposition~\ref{p:voting}.
\end{proof}

Carrying the constants through, the Newton quotient is the linearization of Proposition~\ref{p:lin}. Table~\ref{tab:rates} sets the two quotients side by side, and two differences, both traceable to the atom, produce the gap.

\begin{table}[t]
\centering
\caption{The two Newton quotients. In the classical problem the bandwidth does not cancel and a smoothing bias appears; for the smoothed mode it cancels and the invalid-candidate leakage displayed in the table is superpolynomially small.}
\label{tab:rates}
\begin{tabular}{lccc}
\toprule
 & Systematic part of score & Fluctuation & Curvature\\
\midrule
Classical (fixed density) & $O(h^2)$ (smoothing bias) & $(nh^3)^{-1/2}$ & $f''(m)=O(1)$\\
Smoothed mode (atom) & $h^{-1}\bar\K(\Delta/2h)$ (leakage) & $n^{-1/2}h^{-2}$ & $|\K''(0)|A_\V\,h^{-2}$\\
\midrule
Resulting rate & \multicolumn{3}{c}{$h^2+(nh^3)^{-1/2}\ \Rightarrow\ n^{-2/7}$
\qquad versus\qquad $n^{-1/2}$, all admissible $h$}\\
\bottomrule
\end{tabular}
\end{table}

\emph{(i) Curvature: all of the mass sits inside the bandwidth.} Classically only the $\sim nh$ observations near the peak inform it, and the curvature settles to the fixed number $f''(m)$. Here all of the mass $A_\V$ lies within $O_p(n^{-1/2})\ll h_n$ of the truth, so the curvature is $|\K''(0)|A_\V/h_n^2$. It \emph{grows} as the bandwidth shrinks, at exactly the rate of the fluctuation, and the two cancel in the quotient.

\emph{(ii) Bias: a spike has none.} As noted in Section~\ref{s:method}, a kernel centered on a spike has its maximum exactly at the spike, so the only systematic error is the leakage from the invalid candidates. With no $h^2$ term there is no trade-off to optimize.

None of this contradicts the classical theory, whose lower bounds quantify over fixed densities.

\section{Implementation of the simulation study}\label{app:simstudy}

\paragraph{Sample sizes and replications.}  Each design of Section~\ref{s:sims} is run at 11 sample sizes, $n=100$, 150, 200, 300, 500, 750, 1000, 1500, 2000, 3000 and 5000, with 1000 replications at each. The Monte Carlo standard error of a coverage of 0.95 is 0.007. Each data set has its own seed, determined by the design, $n$ and the replication, and all methods are applied to the same data sets.

\paragraph{Smoothed mode.} In the bandwidth $h_n=0.5\,\mathrm{med}_k(\mathrm{SE}_k)\,n^{1/4}$, the standard error $\mathrm{SE}_k=(\widehat\bSig_{kk}/n)^{1/2}$ is of order $n^{-1/2}$, so $h_n$ is of order $n^{-1/4}$: its ratio to $0.5\,\mathrm{med}_k(\bSig_{kk}^{1/2})\,n^{-1/4}$, which satisfies Condition~\ref{c:band} with $\eta=1/4$, tends to one in probability. In D2 it is about $0.17$ at $n=150$ and $0.10$ at $n=1500$, against a gap of $\Delta=0.3$. $L_n$ is maximized on a grid of 121 points spaced $0.05h_n$ apart within $3h_n$ of each candidate, and the best grid point is refined by Newton steps on $L_n'(x)=0$.

\paragraph{TSHT.} We use the function \texttt{TSHT} of the \texttt{RobustIV} package, version 0.3.1, with \texttt{voting = "MP"}. When it returns more than one voting set, we report the interval from the smallest lower limit to the largest upper limit.

\paragraph{CIIV.} CIIV is our implementation of \citet{windmeijer2021}. The valid set is selected by downward testing with the Sargan statistic at level $0.1/\log n$, and two-stage least squares is then run with the selected instruments as instruments and the others as controls. As a check, in setting S2 of \citet{guo2023} with their invalidity parameter equal to $0.2$, our CIIV and oracle closely reproduce the coverage and length that \citet{guo2023} reports for $n=500$ to 5000.

\paragraph{MBE.} The simple MBE is ported from the \texttt{MendelianRandomization} package, version 0.10. Its bandwidth is $\varphi\times0.9\min(\mathrm{SD},1.4826\,\mathrm{MAD})K^{-1/5}$ with $\varphi=1$, computed from the candidates, and its standard error is the median absolute deviation of 10{,}000 parametric bootstrap draws. It takes $\hat\gamma_k$, $\hat\Gamma_k$ and their standard errors from the same regressions of $D$ and $Y$ on $\bZ$ that define the candidates. The data come from one sample, so the covariance between $\hat\gamma_k$ and $\hat\Gamma_k$ is not zero, and we include it in the variance of each ratio used by the bootstrap.

\paragraph{Oracle and measures.} The oracle is two-stage least squares with the valid instruments as instruments and the invalid ones as controls. In both designs the valid instruments are independent and equally strong, so the oracle weighted average of Theorem~\ref{t:main} has the same asymptotic variance as the oracle, and an interval length ratio of one is the best that can be achieved. For TSHT and CIIV we record whether the selected set contains at least one invalid instrument. The smoothed mode took about one millisecond per fit, against about one second for MBE with 10000 bootstrap draws.

\section{Sample splitting}\label{app:tables}\label{ss:sim-split}

Data reuse can matter for the voting weights $\hat{a}_k^*$ when these are estimated, and Proposition~\ref{p:second} says by how much: the term $n^{-1/2}A_\V^{-1}\sum_{k\in\V}\alpha_{k,n}(\xi_{k,n}-\bar\xi_n)$ contributes $O_p(n^{-1})$ on the $\hat\theta$ scale under the additional assumptions of that proposition, whether or not the weights are estimated from the same sample; dependence between the weight perturbations and the candidate errors can contribute to higher-order bias, but the proposition does not control the expectation of the term. Table~\ref{tab:split} measures it on the model of Section~\ref{ss:design} with ten instruments and $\bm b=(0,0,0,0,\ 0.5,0.5,0.5,\ -0.7,-0.7,\ 1.2)$, at $n=4000$ with $\gamma=(0.70,0.65,0.75,0.70;\,0.35,0.40,0.35;\,0.38,0.35;\,0.36)$, so the four valid instruments are the stronger ones, and $\hat{a}_k^*=1/\widehat\bSig_{kk}$. The kernel is Gaussian and the bandwidth is $h_n=0.8n^{-1/4}$, which also satisfies Condition~\ref{c:band}.

\begin{table}[H]
\centering
\begin{tabular}{lccccc}
\toprule
Weights & bias & sd & coverage & length & length ratio\\
\midrule
Uniform, non-random          & $-0.00016$ & $0.0081$ & $0.949$ & $0.0315$ & $1.01$\\
Same sample                  & $+0.00022$ & $0.0080$ & $0.950$ & $0.0313$ & $1.00$\\
Independent auxiliary sample & $-0.00015$ & $0.0080$ & $0.949$ & $0.0313$ & $1.00$\\
Honest split                 & $-0.00012$ & $0.0114$ & $0.952$ & $0.0445$ & $1.42$\\
\bottomrule
\end{tabular}
\caption{Four ways of obtaining the voting weights, $n=4000$, $R=3000$. ``Independent auxiliary'' draws a fresh sample of size $n$ for the weights only; ``honest split'' uses half the sample for the weights and the other half for the smoothed mode and the variance. Monte Carlo standard error on coverage is $0.004$.}
\label{tab:split}
\end{table}

Paired across replicates, the same-sample estimate exceeds the independent-weight estimate by $3.7\times10^{-4}$ on average, which is detectable at $R=3000$ ($t=33.7$) and of the order $n^{-1}=2.5\times10^{-4}$ that Proposition~\ref{p:second} predicts. It is twenty times smaller than the standard error and leaves coverage unchanged to within Monte Carlo error. Splitting makes the weight perturbations independent of the candidates entering the smoothed mode, which removes this dependence but not the weight-estimation term itself, and costs $42\%$ in interval length, since the smoothed mode is then computed on half the data. Reusing the sample is the better trade.

\end{document}

%% file: macros.tex
\usepackage[margin=1in]{geometry}
\usepackage{amsmath,amssymb,amsthm}
\usepackage{bm}
\usepackage{mathrsfs}
\usepackage{mathtools}
\usepackage{booktabs}
\usepackage{tabularx}
\usepackage{graphicx}
\usepackage{float}
\usepackage{xcolor}
\usepackage{nicefrac}
\usepackage[authoryear,round]{natbib}
\usepackage[]{hyperref}
\hypersetup{
    colorlinks=true,
    linkcolor=blue,
    citecolor=blue,
    urlcolor=blue
}
\def\anon{1}

\newtheorem{theorem}{Theorem}
\newtheorem{lemma}{Lemma}
\newtheorem{condition}{Condition}
\newtheorem{proposition}{Proposition}
\newtheorem{corollary}{Corollary}
\newtheorem{remark}{Remark}

\usepackage{titling}
\usepackage{setspace}
\newcommand{\pto}{\xrightarrow[n \to \infty]{P}}
\newcommand{\dto}{\xrightarrow[n \to \infty]{d}}
\newcommand{\nto}{\xrightarrow[n \to \infty]{}}

\newcommand{\R}{\mathbb{R}}
\newcommand{\E}{\mathbb{E}}
\newcommand{\bSig}{\boldsymbol{\Sigma}}
\DeclareMathOperator*{\argmax}{arg\,max}

\newcommand{\bZ}{\boldsymbol{Z}}
\newcommand{\bgam}{\boldsymbol{\gamma}}
\newcommand{\bpi}{\boldsymbol{\pi}}
\newcommand{\K}{\mathcal{K}}
\newcommand{\kk}{\mathrm{k}}

\newcommand{\V}{\mathcal{V}}          
\newcommand{\mm}{\mu}                 
